\documentclass[reprint,amsmath,amssymb,aps]{revtex4-2}

\usepackage[pdftex]{graphicx}
\usepackage{dcolumn}
\usepackage{bm}
\usepackage{amsmath, amssymb, amsthm}
\usepackage[usenames,dvipsnames]{xcolor}
\usepackage{mathtools}
\usepackage[colorlinks=true,citecolor=blue,linkcolor=blue]{hyperref}
\usepackage{bbm}
\usepackage{comment}
\usepackage{upgreek}
\usepackage{esint}
\usepackage{soul}
\usepackage[normalem]{ ulem } 
\usepackage{floatrow}
\usepackage{verbatim}
\usepackage{braket}
\usepackage{array}
\usepackage{algorithm}
\usepackage{algpseudocode}
\usepackage{enumitem}
\usepackage{subcaption}
\usepackage{multirow}
\usepackage{booktabs}

\newtheorem{theorem}{Theorem}

\setlist[itemize]{parsep=1em, itemsep=1em} % Adjust spacing for itemize
\setlist[enumerate]{parsep=0em, itemsep=1em} % Adjust spacing for enumerate

\newcommand{\PreserveBackslash}[1]{\let\temp=\\#1\let\\=\temp}
\newcolumntype{C}[1]{>{\PreserveBackslash\centering}p{#1}}

\newcommand{\rom}[1]{\uppercase\expandafter{\romannumeral #1\relax}}
\newcommand{\umqz}{U_\text{MQ}^\text{(Z)} }
\newcommand{\umqx}{U_\text{MQ}^\text{(X)} }
\newcommand{\umqp}{U_\text{MQ}^\text{(P)} }

\setcitestyle{numbers,sort&compress}

\begin{document}
	
\title{Efficient optimal Clifford synthesis with global interactions}

\author{Jonathan Nemirovsky}
\author{Lee Peleg}
\author{Amit Ben Kish}
\author{Yotam Shapira}\email{yotam.shapira@quantum-art.tech}

\affiliation{Quantum Art, Ness Ziona 7403682, Israel}

\begin{abstract}
	We study Clifford synthesis using free single-qubit Clifford gates and programmable all-to-all multiqubit Clifford gates, without ancillas. Building on the known worst-case-optimal upper bound of four multiqubit gates, we give complete recognition and synthesis methods for targets realizable with at most one, two, or three such gates. We prove that the one- and two-gate problems admit polynomial-time algorithms and we show numerical evidence of mean runtimes consistent with polynomial scaling of the three-gate problem as well. We also establish polynomial constructibility of the four-gate synthesis and show that four gates are necessary in the worst case even for CNOT circuits. This work provides a broad characterization of Clifford operations from the point of view of global interactions. 
\end{abstract}

\maketitle

\section{Introduction}

Clifford operations (in short, Cliffords), formally defined as the unitaries that map the Pauli group onto itself under conjugation, form an important subset of quantum circuits which are useful for many aspects of quantum computing, such as quantum error correction~\cite{gottesman1997stabilizer,steane1997active}, randomized constructions and unitary designs~\cite{webb2016clifford,dankert2009exact,kueng2015qubit}, circuit optimization~\cite{bravyi2021clifford,nemirovsky2025phase} and benchmarking~\cite{magesan2011scalable,wallman2014randomized,huang2020predicting}. Moreover, while Cliffords on their own are amenable to efficient classical simulation~\cite{aaronson2004improved}, in practice they form sub-routines of quantum algorithms, such that implementing them efficiently and with high-fidelity on quantum computers is crucial.

Arbitrary $n$-qubit Cliffords can be synthesized with $\mathcal{O}(n^2/\log(n))$ CNOT gates (with all-to-all connectivity)~\cite{aaronson2004improved,markov2008optimal,jiang2020optimal,webster2026heuristic}, which is asymptotically optimal in the worst case. However, exact circuit optimization can be computationally hard~\cite{keller2026avariant,li2026vanilla,jorgensen2026clifford}. In contrast, it has been recently shown that equipped with Clifford programmable multiqubit entangling gates, Cliffords can be synthesized with a constant cost of, at most, four such entangling gates~\cite{nemirovsky2026optimal}. The first constant-cost synthesis has been put forward in~\cite{bravyi2022constant}. These results build on a series of constructions
exploiting global interactions and commuting entangling layers~\cite{cleve2025improved,maslov2018use,maslov2022depth,nemirovsky2025reduced,van2021constructing,bravyi2021hadamard}, until finally reaching the provable optimal gate count of at-most four. 

Specifically, following Ref.~\cite{nemirovsky2026optimal}, such multiqubit gates take the form,
\begin{equation}
	\umqp\left(\xi\right)=e^{-i\frac{\pi}{4}\sum_{k=1}^n \xi_{kk} P_k - i\frac{\pi}{4}\sum_{k>j}^n \xi_{kj} (I_k-P_k)(I_j - P_j)},
	\label{eqUmq}
\end{equation}
where $P$ is one of the Pauli operators, $P\in\{X,Y,Z\}$, with $P_k$ the single-qubit Pauli operator, acting on the $k$th qubit and $\xi\in\mathbb{F}_2^{n\times n}$ an arbitrary symmetric matrix of zeros and ones, such that for $k \ne j$, $\frac{\pi}{4}\xi_{kj}$ are phases of correlated $P_k\otimes P_j$ rotations of the $k$th and $j$th qubits and $\frac{\pi}{4}\xi_{kk}$ are phases of single qubit rotations of the $k$th qubit. Concretely, $\umqz$ implements commuting Control-Z (CZ) gates between qubits $j$ and $k$ whenever $\xi_{j,k}=1$, and is therefore Clifford. We note that using a specific Pauli operator $P_k$ per qubit is equivalent, up to single-qubit gates, to using the same Pauli operator on all qubits as is implied in left-hand side of Eq. \eqref{eqUmq}, nevertheless below we use both $\umqx$ and $\umqz$ as these make for a simpler presentation. 

Such gates are natively realized in trapped-ions quantum computers, where the inherent long-range Coulomb interactions between the ions is exploited to generate the arbitrary all-to-all programmability manifested by $\xi$~\cite{feng2023continuous,pogorelov2021compact,yao2022experimental,guo2024site,schwerdt2024scalable,grzesiak2020efficient,shapira2020theory,peleg2026fast,lu2019global,bassler2023synthesis,lu2025implementing,shapira2025programmable,diaz2026arbitrary,huang2026large}. Additional quantum computing modalities have the potential to generate such programmable multiqubit interactions~\cite{evered2023high,jeremy2021asymmetric,cooper2024graph,yongxin2025constant}.

Here we extend the results of Ref.~\cite{nemirovsky2026optimal} by classifying the subsets of Cliffords that can be implemented with fewer than four multiqubit gates and by providing constructive methods to synthesize them. Specifically we provide explicit classification and synthesis protocols for Cliffords that use at most one and two multiqubit gates. As opposed to the hardness results of optimal synthesis with two-qubit gates, here we prove that by using arbitrary and unlimited single-qubit Cliffords and without ancilla qubits, our methods  have polynomial complexity. 

For at most three multiqubit gates, we provide complete decision and synthesis procedures with exponential upper bounds. Numerical benchmarks are consistent with polynomial runtimes over the tested range, while polynomial-time solvability of the general problem remains open. 

The methods provided here are of clear relevance to modalities that support multiqubit gates of the form of Eq.~\eqref{eqUmq}. Surprisingly, they are also useful for modalities with limited or local connectivity, as has been recently shown in Ref.~\cite{maslov2026shallow}.

In addition, we provide supporting details regarding the original four-gate construction and show that its synthesis has as well polynomial complexity, and that the CNOT construction it uses as a subroutine also has an optimal gate count. 

The collection of these results amounts to an almost complete characterization of Cliffords synthesis with multiqubit gates, with the only absent detail is determining the computational complexity of the Cliffords that are amenable to a three-gate synthesis. 

The remainder of the text is organized as follows. Section~II presents numerical benchmarks, and Sec.~III introduces the symplectic representation. Sections~IV--VI develop the decision and synthesis methods for one, two, and three multiqubit gates, respectively. Section~VII establishes polynomial complexity of the four-gate construction and its worst-case optimality for CNOT circuits. Section~VIII summarizes the results and discusses future directions. Additional derivations and proofs are provided in the appendices.

\section{Numerical benchmarks}

\begin{figure}[t]
	\centering
	\includegraphics[width=\columnwidth]{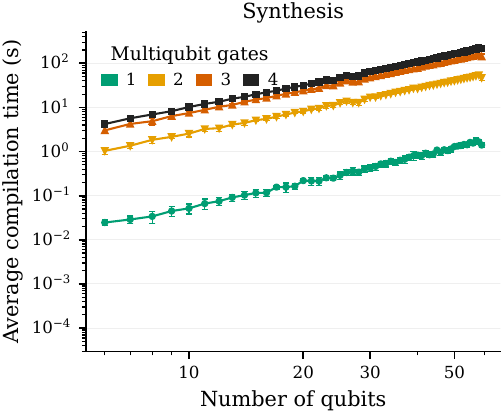}
	\caption{
		Compilation time for inputs generated with one (green), two (yellow), three (red) and four (black) multiqubit layers. Each point is the mean of ten trials; error bars show one sample standard deviation. Both axes are logarithmic. The measured runtimes are consistent with a polynomial scaling of the synthesis.
	}
	\label{figSynthesis}
\end{figure}

\begin{figure}
	\centering
	\includegraphics[width=\columnwidth]{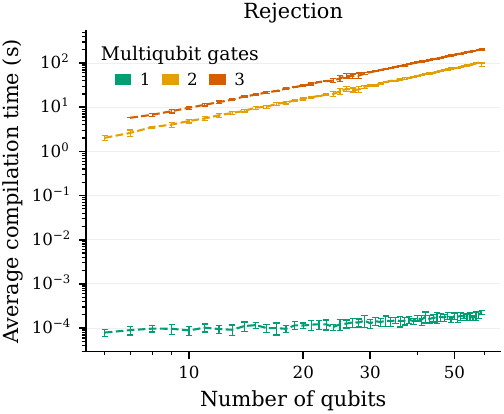}
	\caption{
		Rejection time for synthesis with at most one (green), two (yellow) or three (red) multiqubit gates. Candidates are generated with four multiqubit layers, and successfully synthesized candidates are discarded. Each point averages the retained rejection samples from 10 trials. Error bars show one sample standard deviation when at least two rejection samples are available. Both axes are logarithmic. The measured runtimes are consistent with a polynomial scaling of the decision and subsequent rejection.
	}
	\label{figRejection}
\end{figure}

We first examine the practical performance of the synthesis algorithms developed below. We benchmark separately inputs successfully admitting the synthesis and inputs for which synthesis is rejected, for register sizes ranging between 6 and 59 qubits. The two cases are shown in Figs.~\ref{figSynthesis} and~\ref{figRejection}, respectively.

For the synthesis benchmark, shown in Fig.~\ref{figSynthesis} we construct inputs from alternating layers of single-qubit Clifford gates and multiqubit gates, with one (green), two (yellow), three (red) and four (black) multiqubit layers. Each local layer is generated by a sequence of randomly selected single-qubit gates, drawn from Hadamard gates and rotations. Each multiqubit layer is generated by a sequence of CZ gates between randomly selected qubit pairs (including overlapping qubits). Since the CZ gates commute, this sequence represents a single programmable multiqubit gate. 

For each register size, we generate 10 independent trials. Within each trial, successive input families are obtained by appending another multiqubit layer and another local layer. The resulting circuit and its symplectic matrix are synthesized according to the methods described below. For the three-layer inputs, a time-out is implemented and inputs that do not conclude are halted. In practice, this has not happened for any of the 10 trials and any of the qubit register sizes. The mean compilation time (vertical, log-scale) for each generating layer count (color) and register size (horizontal, log-scale) is shown in Fig.~\ref{figSynthesis}. 

For the rejection benchmark, all candidate inputs are generated with four multiqubit layers. For each target count $\ell=1,2,3$, we attempt synthesis with at most $\ell$ gates. If synthesis succeeds, the candidate is discarded and a new four-layer input is generated. This procedure is repeated until a rejection is obtained, a three-gate search timeout is reached, or 100 candidates have been tested (which occurred for three gate rejection at $n=6$). Thus, the rejection benchmark samples inputs conditionally on the synthesis outcome, rather than measuring the frequency of those outcomes in the Clifford group.

Figure~\ref{figRejection} averages the compilation times of the retained rejection cases. Three-gate search-limit terminations are recorded as undetermined and are not included in the rejection averages. Trials that exhaust the candidate limit without a rejection likewise supply no rejection sample. Each rejection point therefore averages at most ten samples. No rejection benchmark is required for four gates, since every Clifford admits such a realization.

The evaluation is performed on a standard Core Ultra 7 machine running Python code. Independent trials are restricted to one thread per worker. Compilation times are measured using wall-clock timing around the compiler calls. Input generation, conversion to the symplectic representation, and subsequent verification are excluded. 

The observed runtimes grow moderately over the tested range and are consistent with polynomial scaling for these input ensembles. The one-gate rejection test is substantially faster than synthesis, whereas the two- and three-gate rejection times are closer to their corresponding compilation times. These measurements complement the polynomial complexity guarantees established below for the one-, two-, and four-gate constructions.

\section{Symplectic representation}

Our methods and proofs are written using the symplectic representation of Cliffords, thus we provide a concise overview of it. An $n$-qubit Pauli-string, $P=P_1\otimes\cdots\otimes P_n$, with $P_k\in\{I,X,Y,Z\}$ can be written, up to a phase factor, as $P=X_1^{a_1}Z_1^{b_1}\otimes\cdots X_n^{a_n}Z_n^{b_n}$ where $a$ and $b$ are $n$-dimensional binary vectors. It is conventional to write them as the $2n$-dimensional binary vector in the \textit{basis ordering}, $p=\mathcal{S}(P)=\left(a\mid b\right)\in\mathbb F_2^{2n}$, which constitutes the symplectic representation of $P$, denoted by $\mathcal{S}(P)$. Specifically, a Pauli operator acting exclusively on the $k$th qubit takes one of the forms $p_k\in\mathcal{P}_k=\left\{\left(e_k|0\right),\left(0|e_k\right),\left(e_k|e_k\right)\right\}$, corresponding to $\left\{x_k,z_k,y_k\right\}$, with $e_k\in\mathbb{F}_2^n$ the $k$th standard basis vector.

Cliffords map Pauli strings to Pauli strings under conjugation. Modulo phases, multiplication of Pauli operators corresponds to addition of their corresponding symplectic vectors. Since Clifford conjugation preserves multiplication, it induces a linear transformation on these vectors. Thus, the symplectic representation of a Clifford operating on $n$-qubits, $U_C$ is given by $\mathcal{S}(U_C)\in GL\left(2n,\mathbb{F}_2\right)$ i.e. a $2n\times2n$ matrix with binary entries (and not a $2^n\times2^n$ matrix with complex entries). This compact representation underpins the classical simulability of Cliffords. Each Clifford determines a unique symplectic matrix, $U_C\mapsto \mathcal{S}(U_C)$. The mapping can be inverted up to a global phase and multiplication by a Pauli string. Given the $U$s signed Pauli action, the required Pauli correction can be computed efficiently~\cite{proctor2023simple}. Conjugation by $U_C^{-1}$ induces the inverse transformation on Pauli vectors. Therefore, $\mathcal{S}(U_C^{-1})\mathcal{S}(U_C)=I$, so $\mathcal{S}(U_C)$ is invertible and $\mathcal{S}(U_C^{-1})=\mathcal{S}(U_C)^{-1}$.

Below we synthesize Cliffords using $\umqz$ and $\umqx$, which take the symplectic forms,
\begin{align}
	\mathcal{S}(\umqz(\zeta)) =
	\begin{bmatrix}
		I_n & 0 \\
		\zeta & I_n
	\end{bmatrix}, \label{eqSumqz}\\ 
	\mathcal{S}(\umqx(\xi))=
	\begin{bmatrix}
		I_n & \xi \\
		0 & I_n
	\end{bmatrix},\label{eqSumqx}
\end{align}
with $\zeta$ and $\xi$ symmetric matrices as in Eq.~\eqref{eqUmq} and $I_n$ the $n\times n$ identity operator~\cite{nemirovsky2025reduced}. A useful lemma is that any symplectic matrix satisfying $\mathcal S(U_C)z_k=z_k$ for every $k$ has the form $\mathcal S(\umqz(\zeta))$ for some symmetric $\zeta$. The proof is given in Appendix~\ref{subsecPreserving}.

We will also make use of Hadamard and phase-gate layers, which are layers in which Hadamard gates or phase gates operate on some of the qubits. These are represented by,
\begin{align}
	\mathcal{S}(H(h)) =
	\begin{bmatrix}
		D & J \\
		J & D
	\end{bmatrix},\qquad
		\mathcal{S}(S(s)) =
	\begin{bmatrix}
		I_n & 0 \\
		\text{Diag}(s) & I_n
	\end{bmatrix},\label{eqH}	
\end{align}
where $h,s\in\mathbb{F}_2^n$ is an $n$-dimensional vector such that $h_{k}=1$ and $s_{k}=1$ indicates a Hadamard and phase gate, respectively, operating on the $k$th qubit (and $0$ otherwise), $J=\text{diag}(h)$ and $D=J+I_n$.

Pauli strings either commute or anti-commute. This is represented in their vector form by the matrix,
\begin{equation}
	\Omega = \begin{bmatrix}
		0 & -I_n \\
		I_n & 0
	\end{bmatrix},
\end{equation}
such that two Pauli vectors in their symplectic representation, $u,v \in \mathbb{F}_2^{2n}$ commute (anti-commute) if $u^T \Omega v=0$ ($u^T \Omega v=1$)~\cite{dehaene2003clifford}. Clifford operators must preserve these commutation relations, yielding the condition,
\begin{equation}
	\mathcal{S}(U_C)^T\Omega \mathcal{S}(U_C)=\Omega.
	\label{eqSymplecticConditon} 
\end{equation}

In what follows below we exclusively use the symplectic representation and therefore for the sake of neater presentation drop the $\mathcal{S}\left(\cdot\right)$ and mark both the Clifford unitary operator and its symplectic representation with the same notation, $U$. 

\section{Synthesis with one multiqubit gate}

Cliffords amenable to a single multiqubit gate realization (with no limit on the number of single-qubit gates) have the form,
\begin{equation}
	U_1=L_\text{out}\umqz(\zeta)L_\text{in},\label{eqU1}
\end{equation}
where $L_\text{in}$ and $L_\text{out}$ are layers of single qubit gates. 

For an input Clifford, $U$, we define the $k$th qubit as \textit{removable}, if at least one of its Pauli strings, $p_k$ is mapped under $U$ to another of its Pauli strings, i.e. $U p_k=p^\prime_k$. The term `removable' does not imply that a qubit is decoupled from other qubits rather that it can be removed from the search problem, detailed below. 

For a removable qubit we can define single-qubit Cliffords, $R$ and $R^\prime$, such that,
\begin{equation}
	R_k z_k=p_k, \qquad R_k^\prime z_k=p^\prime_k.\label{eqRk}
\end{equation} 
Thus $(R_k^\prime)^{-1} U R_k$ maps $z_k$ to $z_k$. If all of the qubits are removable, define,
\begin{equation}
	R=\prod_{k=1}^n R_k, \qquad R^\prime=\prod_{k=1}^n R^\prime_k.\label{eqR}
\end{equation} 
The transformed Clifford $(R^\prime)^{-1}U R$ maps $z_k$ to $z_k$ for all $k=1,..,n$ and therefore has a synthesis of the form $U_1$. This is stated precisely in the Theorem,

\begin{theorem}[Single multiqubit gate decision and synthesis] \label{thExists1}
	A symplectic matrix, $U\in GL(2n,\mathbb{F}_2)$ has the form of Eq.~\eqref{eqU1} if and only if all of the qubits are removable. In this case, define $R=S(s)H(h)$ and $R^\prime=S(s^\prime)H(h^\prime)$, with $S$ and $H$ defined in Eq.~\eqref{eqH} and choose $s$, $s^\prime$, $h$ and $h^\prime$ according to Eqs.~\eqref{eqRk} and~\eqref{eqR}, which can always be done. Define $\umqz(\zeta)=(R^\prime)^{-1}U R$, such that a single multiqubit gate synthesis is given by $U=R^\prime\umqz(\zeta)R^{-1}$.
\end{theorem}

A full proof of Theorem~\ref{thExists1} is given in Appendix~\ref{subsecSingleProof}. The decision algorithm tests, for each $k$, whether at least one of $Ux_k$, $Uy_k$ and $Uz_k$ belongs to $\mathcal P_k$. If every qubit passes, the selected axes determine $R,R'$ and $\zeta$.

The vectors $Ux_k$ and $Uz_k$ are columns of $U$, while $Uy_k=Ux_k+Uz_k$. Each removability test therefore costs $O(n)$ operations, and all tests cost $O(n^2)$. Applying the local boundary transformations also costs $O(n^2)$, after which $\zeta$ is read from the lower-left block. Thus decision and symplectic synthesis have a polynomial complexity of $O(n^2)$.

A corollary to Theorem \ref{thExists1} is decision and synthesis for the structure,
\begin{equation}
	U_{1,\Pi}=L_\text{out}\umqz(\zeta)L_\text{in}\Pi,\label{eqU1perm}
\end{equation}
which also includes an arbitrary qubit permutation layer, $\Pi$. Equation~\eqref{eqU1perm} holds if and only if there is a permutation $\pi$ and single-qubit Pauli vectors $p_k,p'_{\pi(k)}$, supported on $k$ and $\pi(k)$ respectively, such that $Up_k=p'_{\pi(k)}$ for every $k$. Indeed, every qubit of $U\Pi^{-1}$ is then removable, so Theorem~\ref{thExists1} applies.

\section{Synthesis with two multiqubit gates}

Cliffords amenable to a two multiqubit gate realization (with no limit on the number of single-qubit gates) have the form,
\begin{equation}
	U_2=L_\text{out}\umqz(\zeta)H(h)\umqx(\xi)L_\text{in},\label{eqU2}
\end{equation}
where $L_\text{in}$ and $L_\text{out}$ are layers of single-qubit gates and $H(h)$ is defined according to Eq.~\eqref{eqH}. One would expect a general middle single-qubit layer, $L_\text{mid}$, between the two multiqubit gates. However such a layer can always be decomposed to a layer of single-qubit $X$-rotations, followed by a layer of Hadamard gates and followed by a layer of single-qubit $Z$-rotations. The $\umqx$ and $\umqz$ gates can absorb the $X$ and $Z$-rotations, leaving only the middle Hadamard layer ()see Appendix~\ref{subsecMiddleReduction}). 

The decision problem for the existence of a two multiqubit gate decomposition for a given input Clifford, $U$, and its synthesis are detailed below in a few steps. First, we show that if the `boundary' layers, $L_\text{in}$ and $L_\text{out}$, are known, the problem is straightforward. Second, we extend the synthesis criteria to the general case and uncover an underlying graph structure. Lastly we provide an efficient recipe for determining existence of the synthesis and the boundary layers.

\subsection{Boundary-less decomposition}

We consider a simpler problem, determining whether an input Clifford, $U$, can be decomposed to,
\begin{align}
	\widetilde{U}_2&=\umqz H(h)\umqx\\
	&=\begin{bmatrix}
		D & D\xi+J \\
		\zeta D+J & \zeta(D \xi+J)+J \xi + D
	\end{bmatrix},\label{eqU2Boundryless}
\end{align}
with $J=\text{diag}(h)$ and $D=J+I_n$ as in Eq.~\eqref{eqH}. The form of $\widetilde{U}_2$ already exposes a first condition, the upper-left block of $U$ is required to be diagonal. Assuming this is indeed the case, we can identify it with $D(h)=\text{diag}(h)+I_n$, i.e $h_k=D_{k,k}+1$. 

We consider the special case $h=0$, i.e. no Hadamard gates at all. We have,
\begin{equation}
	U=\begin{bmatrix}
		I_n &A \\
		B & M
	\end{bmatrix},\quad \widetilde{U}_{2,h=0}=\umqz(\zeta)\umqx(\xi)=\begin{bmatrix}
		I_n & \xi \\
		\zeta & \zeta\xi+ I_n
	\end{bmatrix}.\label{eqU2BoundrylessNoH}
\end{equation}
Thus $A$ and $B$ can be read-off directly, and symplecticity through Eq.~\eqref{eqSymplecticConditon} implies $A=A^T$, $B=B^T$ and $M=BA+I_n$. In other words a symplectic matrix with $I_n$ on its upper-left block can be synthesized with two multiqubit gates and no Hadamard gates.

Back to the general non-zero $h$ case. For simplicity, we order the qubits with $K=\{k:h_k=0\}$ first and $R=\{k:h_k=1\}$ second. The distinction between the two sets can be understood by following an input $x_k$ through the gate layers.

For $k\in K$, the input $x_k$ passes unchanged through $\umqx$ and the Hadamard layer, after which it acquires $Z$ components from $\umqz$. Consequently, the $KK$ sector has the same structure as the case with no middle Hadamards,
\begin{equation}
	\xi_{KK}=A_{KK},\quad
	\zeta_{KK}=B_{KK},\quad
	M_{KK}=I_K+B_{KK}A_{KK}.
\end{equation}

For $k\in R$, the input $x_k$ passes $\umqx$ unchanged, is transformed to $z_k$ by the Hadamard, and then passes unchanged through $\umqz$. Thus the central circuit must satisfy $\widetilde Ux_k=z_k$, i.e. it is removable. In addition, preservation of commutation, requires $A_{k,:}=e_k^T$ and $B_{:,k}=e_k$. Moreover, the $RR$ sector has a freedom in the synthesis, only the sum of the two coupling matrices $\zeta_{RR}+\xi_{RR}$, is fixed. This is because an $XX$ coupling between two qubits in $R$ becomes a $ZZ$ coupling when passed through their middle Hadamards, so its contribution may be assigned to either multiqubit layer. 

These arguments are combined in the following,
\begin{theorem}[Two multiqubit gate boundary-less decision and synthesis]\label{thExist2Boundaryless}
	A symplectic matrix, $U=\begin{bmatrix}
		D & A \\
		B & M
	\end{bmatrix}\in GL(2n,\mathbb{F}_2)$ with $D=\text{diag}(h)+I_n$ diagonal, has the form of Eq. \eqref{eqU2Boundryless} if and only if, for every $k$ with $h_k=1$ ($D_{kk}=0$) the $k$th row of $A$, satisfies, $A_{k,:}=e_k^T$ and the $k$th column of $B$ satisfies, $B_{:,k}=e_k$, with $e_k$ the $k$th standard basis vector of $\mathbb{F}_2^n$. In this case we reorder the qubits according to $K$ and $R$ above and a synthesis is given by the choice,
	\begin{equation}
		\xi=\begin{bmatrix}
			A_{KK} & A_{KR} \\
			A_{KR} ^T& 0
		\end{bmatrix}, \qquad
		\zeta=\begin{bmatrix}
			B_{KK} & B^T_{RK} \\
			B_{RK} & Q
		\end{bmatrix},
	\end{equation}
	with $Q=M_{RR}+B_{RK}A_{KR}$ and $h_k=D_{k,k}+1$.
\end{theorem}

As in Theorem~\ref{thExists1}, here as well the theorem gives a polynomial-time method for both the decision with complexity $\mathcal{O}(n^2)$, and the synthesis with complexity $\mathcal{O}(n^3)$. Its proof is given in full in Appendix~\ref{subsecBoundaryFree}. 

The choice for $\xi$ and $\zeta$, manifested by $Q$, is not unique. Specifically we can redefine $\xi_{RR}\mapsto\xi_{RR}+T_{RR}$ and $\zeta_{RR}\mapsto\zeta_{RR}+T_{RR}$ for any symmetric matrix $T_{RR}$. This allows for further optimization, e.g. of hardware resources required to implement the multiqubit gates~\cite{nemirovsky2026efficient,nemirovsky2026optimal,peleg2026fast}.

\subsection{Recovering the boundary Cliffords}

We extend to the general two multiqubit gate synthesis by considering candidates for the boundary layers, $L_\text{in}$ and $L_\text{out}$, removing them by defining, 
\begin{equation}
	\widetilde{U}=L_{\text{out}}^{-1} U L_{\text{in}}^{-1},
\end{equation}
and testing $\widetilde{U}$ for synthesis according to Theorem~\ref{thExist2Boundaryless}. 

Indeed, we decompose the boundary layers to their independent single-qubit contributions, $L_\text{in}=\prod_{k=1}^n L_{\text{in},k}$, and write,
\begin{equation}
	L_{\text{in},j}^{-1}=\begin{bmatrix}
		v_j & \bar{v}_j
	\end{bmatrix},\label{eqvj}
\end{equation} 
where $v_j\in\mathcal{A}=\left\{\left(1,0\right)^T,\left(0,1\right)^T,\left(1,1\right)^T\right\}$, that is, it is an \textit{axis vector} corresponding to Pauli $X$, $Z$ and $Y$ strings, and $\bar{v}_j$ corresponding to a vector that completes $L_{\text{in},k}$ to an invertible matrix, making it Clifford (see Appendix~\ref{subsecInvertibleSymp}). Similarly we define,
\begin{equation}
	L_{\text{out},i}^{-1}=\begin{bmatrix}
		u_i^T \\ \bar{u}_i^T
	\end{bmatrix}.\label{equi}
\end{equation} 

We make use of a convenient change of the representation of Pauli strings from the basis ordering to the \textit{qubit ordering}, i.e. $p=\left(a\mid b\right)\mapsto\left(a_1,b_1,...,a_n,b_n\right)$. Furthermore we denote the $2\times2$ block with output-qubit index $i$ and input-qubit index $j$ by $U_{ij}$. That is for $p_\text{out}=U p_\text{in}$ the $U_{ij}$ entries multiply $a_j$ and $b_j$ in $p_\text{in}$ and sets values in $a_i$ and $b_i$ in $p_\text{out}$. This ordering will be used for the remainder of the two multiqubit synthesis section.

With these definitions we transform an input Clifford block by removing its boundary layers, $\widetilde{U}_{ij}=L_{i,\text{out}}^{-1} U_{ij} L_{\text{in},j}^{-1}$. The upper left entry of the transformed block reads,
\begin{equation}
	\widetilde{D}_{ij}=u_i^T U_{ij} v_j,
\end{equation}
such that $\widetilde{D}$ is diagonal if and only if,
\begin{equation}
	\widetilde{D}_{ij}=0,\qquad i\neq j.\label{eqcondD}
\end{equation}

According to Theorem~\ref{thExist2Boundaryless}, whenever $\widetilde D_{ii}=0$, a valid synthesis requires
\begin{equation}
	\widetilde{U}_{ii}=\begin{bmatrix}
		0 & 1 \\
		1 & g
	\end{bmatrix},\label{eqUii}
\end{equation}
where $g\in\mathbb F_2$. This block is invertible, so $U_{ii}$ must also be invertible. In addition, for every $j\ne i$, the first row of $\widetilde U_{ij}$ and the first column of $\widetilde U_{ji}$ must vanish. These are precisely the off-diagonal parts of $A_{i,:}=e_i^T$ and $B_{:,i}=e_i$.

All in all we have shown the following theorem,
\begin{theorem}[Boundary criterion]\label{thExist2Reduction}
	A symplectic matrix, $U\in GL(2n,\mathbb{F}_2)$ has the form of Eq. \eqref{eqU2} if and only if there are non-zero vectors $u_i,v_j\in\mathbb{F}_2^2$ and bits $d_i$ such that,
	\begin{align}
		u_i^T U_{ij} v_j&=0,&& i\neq j,\label{eqaxisoffdiag}\\
		u_i^T U_{ii}v_i&=d_i,&& 1\leq i\leq n,\label{eqaxisdiag}
	\end{align}
	and, whenever $d_i=0$,
	\begin{align}
		\textnormal{rank } U_{ii}&=2,\label{eqaxisrank}\\
		u_i^T U_{ij}&=0,&&i\neq j,\label{eqaxisleftnull}\\
		U_{ji}v_i&=0,&&i\neq j.	\label{eqaxisrightnull}
	\end{align}
\end{theorem}

Theorem~\ref{thExist2Reduction} formalizes the decision problem in a concrete manner, i.e. a synthesis exists if a set of axis vectors, $u_i$ and $v_j$ with $i,j=1,...,n$ is found which satisfy the specified criteria, in which case the boundary layers may be removed and the synthesis in Theorem~\ref{thExist2Boundaryless} is applied. A rigorous proof of Theorem~\ref{thExist2Reduction} is shown in Appendix~\ref{subsecBoundaryCrit}

Similarly to above, denoting $R$ as the set of removable qubits and $K$ for non-removable qubits, then for $k\in R$ obtaining $u_k$ and $v_k$ is immediate. Assuming $U p_k=p_k^\prime$, we set,
\begin{equation}
	v_k=p_k,\qquad u_k=\omega p_k^\prime=\begin{bmatrix}
		0 & 1 \\
		1 & 0
	\end{bmatrix}p_k^\prime,\label{eqRemovableAxes}
\end{equation}
where the equation is to be understood as operating in the $\mathbb{F}_2^2$ subspace of the $k$th qubit (as $p_k$ and $p_k^\prime$ are trivial in all of their remaining entries).

This choice is equivalent to setting $L_{\text{in},k}p_k=x_k$ and $L_{\text{out},k}z_k=p_k^\prime$, such that $\widetilde{U}x_k=z_k$. Indeed this choice satisfies all the requirements of Theorem~\ref{thExist2Reduction} for the $k$th qubits with $d_k$=0 (see Appendix~\ref{subsecAxisChoice}). Checking for removability of all $n$ qubits can be done efficiently, simply by checking the propagation of the three possible Pauli axes per qubit.

After recognizing all of the removable qubits and fixing their axis vectors the remaining conditions to satisfy in Theorem~\ref{thExist2Reduction} are Eqs.~\eqref{eqaxisoffdiag} and~\eqref{eqaxisdiag}, i.e,
\begin{align}
	u_i^T U_{ij} v_j&=0,&& i,j\in K,\quad i\neq j\label{eqKaxisoffdiag}\\
	u_i^T U_{ii}v_i&=1,&& i\in K,\label{eqKaxisdiag}
\end{align}

They can be solved directly with a brute-force method, i.e. searching over the $3^{2\left|K\right|}$ combination of axis vectors for satisfaction of Eqs.~\eqref{eqKaxisoffdiag} and~\eqref{eqKaxisdiag}. Next we show that the different axis vectors are coupled such that the problem can be solved in polynomial complexity.

\subsection{Underlying graph structure}

In what follows we are only concerned with non-removable qubits, $i,j,k\in K$. We consider the rank of a $U_{ij}$ block. For rank-0 Eq.~\eqref{eqKaxisoffdiag} is satisfied automatically. For rank-1, the block has a factorization $U_{ij}=a_{ij} b_{ij}^T$ with $a_{ij},b_{ij}\in\mathcal{A}$. We then have,
\begin{equation}
	0=u_i^T U_{ij} v_j=(u_i^T a_{ij})(b_{ij}^T v_j),
\end{equation}
thus,
\begin{equation}
	u_i=a_{ij}^\perp\quad\text{or}\quad v_j=b_{ij}^\perp,\label{eqrank1} 
\end{equation} 
with $a_{ij}^\perp$ and $b_{ij}^\perp$ the unique vectors in $\mathcal{A}$ that are orthogonal to $a_{ij}$ or $b_{ij}$ respectively. Thus a rank-1 block, $U_{ij}$, generates an `or' constraint between $u_i$ and $v_j$.

For rank-2, i.e. for $U_{ij}$ invertible, we define $\rho_{ij}(v)=(U_{ij} v)^\perp$ such that, 
\begin{equation}
	u_i^T U_{ij} v_j=0\Leftrightarrow u_i=\rho_{ij}(v_j).
\end{equation}
Since $\rho$ is invertible we also have $v_j=\rho_{ij}^{-1}(u_i)$. Thus a rank-2 block, $U_{ij}$, generates a bijective relation between $u_i$ and $v_j$. 

Furthermore from the structure of Eq.~\eqref{eqU2Boundryless} we note that for $i\neq j$,
\begin{equation}
	\operatorname{det}\widetilde{U}_{ij}=d_i \xi_{ij} d_j \zeta_{ji}=d_j \xi_{ji} d_i \zeta_{ij}=\operatorname{det}\widetilde{U}_{ji},\label{eqDetIffDet}
\end{equation}
where we used the fact that $\xi$ and $\zeta$ are symmetric and $D$ is diagonal. Thus a general structural constraint on the input is that $\widetilde{U}_{ij}$ is invertible if and only if $\widetilde{U}_{ji}$ is invertible as well. Since the boundary layers do not change block ranks, this is a preliminary rejection test on the input matrix, which is in fact required for all qubits in $K$ and $R$ alike.

We note that for removable qubits, due to Eqs.~\eqref{eqaxisrank},~\eqref{eqaxisleftnull} and~\eqref{eqaxisrightnull}, its corresponding off-diagonal blocks can only be of rank-0 or rank-1, and their resulting constraints are satisfied.

The rank-2 blocks give rise to a graph structure, $G$ with vertex set $K$ and an edge $\{i,j\}$ for rank-2 blocks $U_{ij}$. It is useful to define the doubled graph $\widehat{G}$, with two nodes per vertex, $U_i$ and $V_i$, representing $u_i$ and $v_i$ respectively. Since $\operatorname{det}\widetilde{U}_{ij}=\operatorname{det}\widetilde{U}_{ji}$ every edge $\{i,j\}$ on $G$ gives two edges on $\widehat{G}$, $U_i\leftrightarrow V_j$ and $U_j\leftrightarrow V_i$. Thus, along an edge of $\widehat{G}$, knowing one axis vector determines the other via $\rho_{ij}$ and its inverse. If two paths along $\widehat{G}$ assign different axis vectors to a vertex this candidate solution is rejected.

For a connected bipartite component $C$ of the graph $G$, with partitions $P$ and $Q$, the part of $\widehat{G}$ inheriting from $C$ has exactly two connected components,
\begin{align}
	\widehat{C}_1&=\left\{U_i:i\in P\right\}\cup\left\{V_j:j\in Q\right\},\\
	\widehat{C}_2&=\left\{V_i:i\in P\right\}\cup\left\{U_j:j\in Q\right\}.\label{eqC1C2}
\end{align}
Thus, for such a bipartite component, $C$, we are required to choose one axis vector for $\widehat{C}_1$ and one for $\widehat{C}_2$, there are at most, 9 such axis vector pairs.

\begin{figure}
	\centering
	\includegraphics[width=\columnwidth]{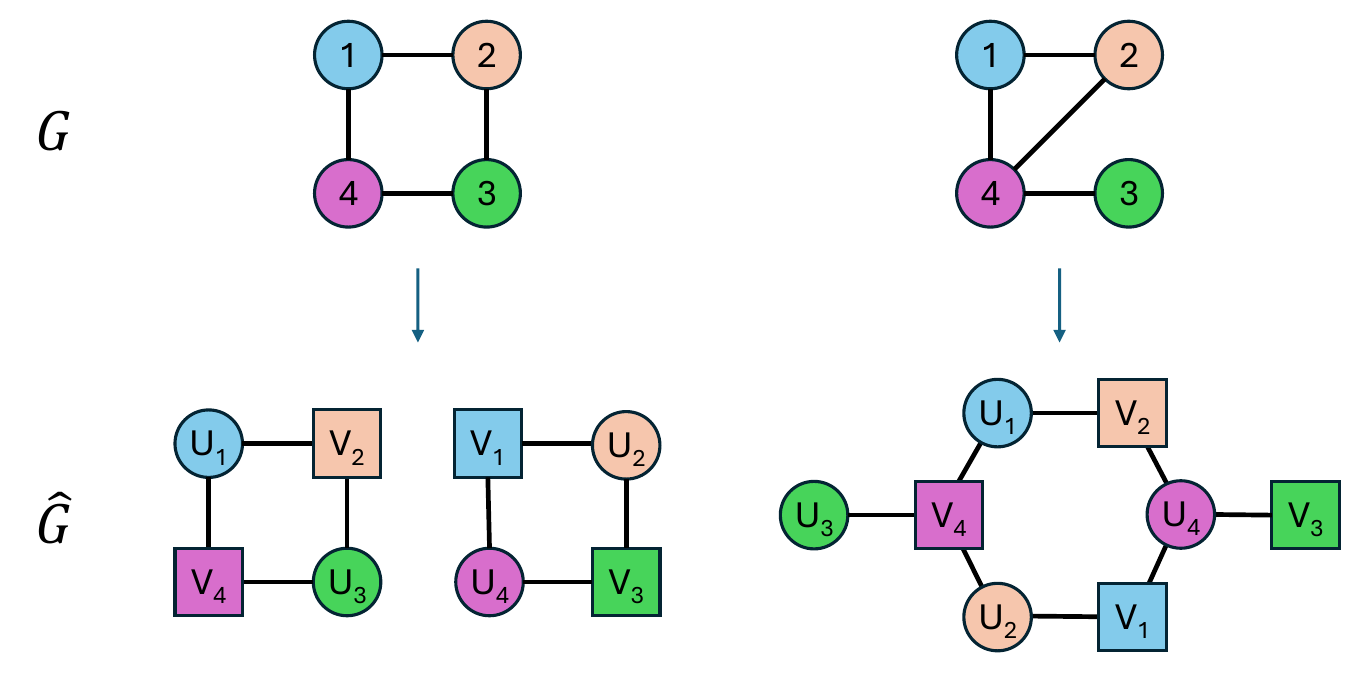}
    \caption{Graph $G$ and double graph structure $\widehat G$. Each qubit $i$ gives two vertices $U_i,V_i$, and each edge $\{i,j\}$ gives the two edges $\{U_i,V_j\}$ and $\{V_i,U_j\}$. In $\widehat G$, circles and squares distinguish the two types of axis variables and colors identify the original qubit index. Left: A bipartite graph. Its doubled graph has two connected components. Right: A graph containing an odd cycle. Its doubled graph is connected.}
\label{figGraph}
\end{figure}

Alternatively, if $C$ is not bi-partite then it contains an odd cycle, and the part of $\widehat{G}$ inheriting from $C$ is connected. In this case we are required to choose a single axis vector for $\widehat{C}$, out of 3 possibilities. Figure~\ref{figGraph} shows the two options of $C$, i.e. bipartite or containing an odd cycle, and the corresponding doubled graph.

For every such choice of axis vectors for $C$ (at most 9), we: (1) propagate all $u_i$ and $v_i$ using $\rho$, and verify all the rank-2 relations agree, (2) verify that $u_i^T U_{ii} v_i=1$ for all $i\in C$, and (3) verify all rank-1 conditions internal to $C$ are satisfied via Eq.~\eqref{eqrank1}. 

All of the axis vector choices for which the three conditions are satisfied form a \textit{local state list}, $D_C$, of allowed choices. The term `state' is used instead of `axis vector' in order to accommodate both the possibility of a pair of axis vectors in the bipartite case or the single axis vector in the odd cycle case.

As $\left|D_C\right|\leq9$, at this stage the number of candidate solutions is $\prod_{C\in G}\left|D_C\right|$, which may still be exponential in $n$. The remaining rank-1 constraints that link distinct connected components of $G$ are required to further simplify the decision and synthesis.

\subsection{Satisfying cross-component rank-1 conditions}

A rank-1 block, $U_{ij}=a_{ij} b_{ij}^T$, with $i\in C$ and $j\in C^\prime$, two disjoint connected components, generates a cross-component condition which we are required to satisfy, given by Eq.~\eqref{eqrank1}, namely,
\begin{equation}
	x_{C,\mu}=q_{ij}\quad\text{or}\quad x_{C^\prime,\nu}=w_{ij},\label{eqOrCondition}
\end{equation}
Here $q_{ij}$ and $w_{ij}$ are the corresponding values, obtained by propagating $a_{ij}^{\perp}$ and $b_{ij}^{\perp}$ back through $\rho$ and its inverse, $x_C\in D_C$ is the local state and the indices $\mu$ and $\nu$ select one of its one or two axis vectors corresponding to an odd cycle or bipartite structure. These conditions can also constrain propagated values, using $\rho$ and its inverse. 

For a pair of components, $C$ and $C^\prime$, we construct a compatibility table, $R_{CC^\prime}\subseteq D_C\times D_{C^\prime}$, such that a pair $(x_{C},x_{C^\prime}) \in R_{CC^\prime}$ if it satisfies all of the rank-1 cross-component conditions between $C$ and $C^\prime$. Such a table is maintained for every pair of distinct components. If no rank-1 condition connects a pair initially, its table is initialized to $D_C\times D_{C'}$.

\subsection{Decision and synthesis algorithm}

While $D_C$ and $ R_{CC^\prime}$ enumerate valid local solutions, they do not necessarily correspond to a valid synthesis as some choices of states may cause conflicting conditions. Thus, we prune the local state lists, $D_C$, and the compatibility tables, $R_{CC^\prime}$, using the following deletion rules:
\begin{enumerate}
	\item \label{itmDelete1} Delete $x\in D_C$ if there is some other component, $C^\prime$ for which no $y\in D_{C^\prime}$ satisfies $(x,y)\in R_{CC^\prime}$.
	\item \label{itmDelete2} Delete  $(x,y)\in R_{CC^\prime}$ if there exists a third component, $E$, for which no $z\in D_E$ satisfies $(x,z)\in R_{CE}$ and $(y,z)\in R_{C^\prime E}$.
\end{enumerate}
	
\begin{figure}
	\centering
	\includegraphics[width=\columnwidth]{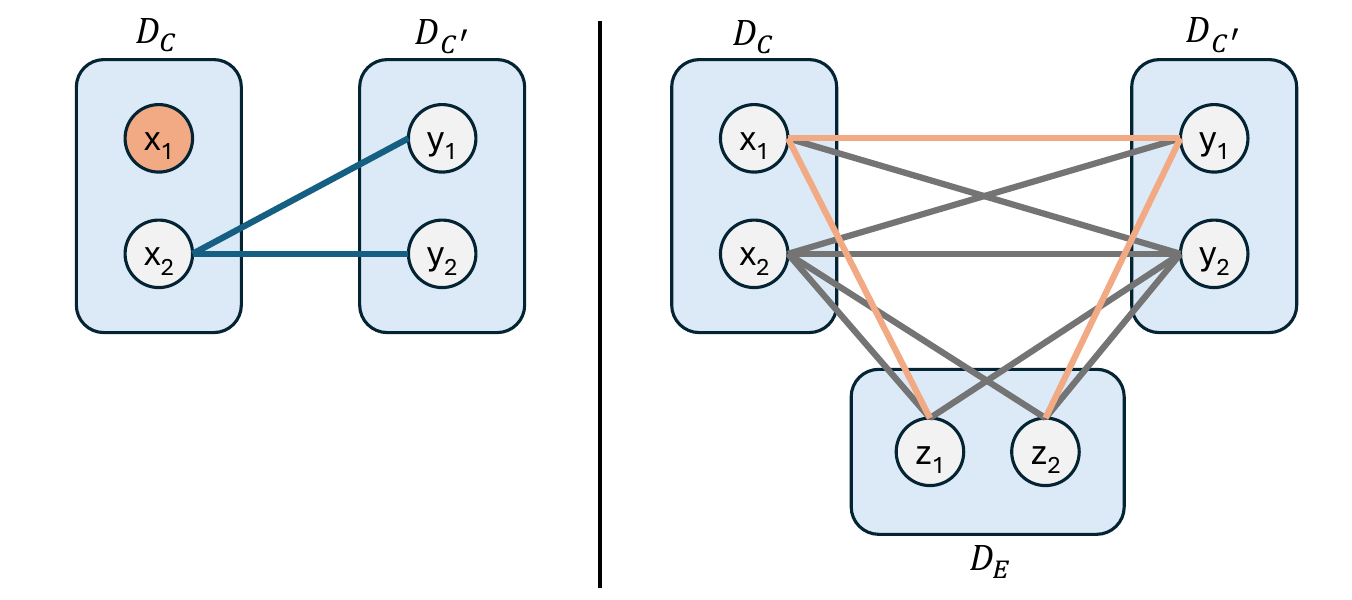}
	\caption{The two deletion rules. Circles denote local states, and lines denote allowed pairs between the displayed domains. Left: Rule~\ref{itmDelete1} removes a state $x_1\in D_C$ (red circle) if it has no support in some other domain $D_{C^\prime}$. Right: Rule~\ref{itmDelete2} removes the pair $(x_1,y_1)\in R_{CC'}$ because it has no common support in $D_E$. The orange edges highlight this pair and its separate supports: $x_1$ is supported only by $z_1$, whereas $y_1$ is supported only by $z_2$.}
	\label{figRules}
\end{figure}

In other words, Rule~\ref{itmDelete1} removes local states that don't have support in all other components and Rule~\ref{itmDelete2} removes a pair from a compatibility table that doesn't have a common support in all other components. Figure~\ref{figRules} shows a depiction of the two rules.

We note that Rule~\ref{itmDelete2} is not derived from Rule~\ref{itmDelete1}, e.g. consider $(x,y)\in R_{CC^\prime}$, $R_{C E}=\left\{(x,z_0),(x',z_1)\right\}$ and $R_{C^\prime E}=\left\{(y,z_1),(y',z_0)\right\}$. While rule (1) does not delete $x$ or $y$, their pairing has no common support in $E$ and is therefore deleted from $R_{CC'}$ by Rule~\ref{itmDelete2}.

We apply Rules~\ref{itmDelete1} and~\ref{itmDelete2} to a fixed point, that is apply them repeatedly until no further deletion is possible. Whenever a state is deleted, we delete all table entries containing it. Every deletion removes an entry lacking support in the current tables and subsequent deletions cannot create support, an entry eligible for deletion remains eligible until it is removed. Thus the fully iterated deletion rules have the same fixed point under any exhaustive update order.

While deletion may seem to change the `intrinsic' structure of the compatibility tables, in fact the reduced, post-deletion, tables retain a description given by a combination of `or' conditions similar to Eq.~\eqref{eqOrCondition}. 

To show this we use the following observation. Within a nonempty $D_C$ with one or two coordinates, any unsatisfiable collection of coordinate requirements of the form, $z_\alpha=a$, has an unsatisfiable subset of size at most two. Indeed, either two requirements disagree on one coordinate, or all requirements reduce to at most one equality per coordinate which are not supported in $D_C$.

Initially, the tables have their original rank-1 condition description. To analyze deletion, we apply Rule~\ref{itmDelete1} to a fixed point before each batch of updates under Rule~\ref{itmDelete2}, evaluating each batch against the current tables.
Rule~\ref{itmDelete1} only restricts the local sets $D_C$, thus it does not change the intrinsic table structure. For Rule~\ref{itmDelete2}, fix states $x\in D_{C}$ and $y\in D_{C^\prime}$ and consider their common support in a third component $E$. Each `or' condition involving $x$ or $y$ either is already satisfied or forces one coordinate of $z\in D_E$.

If common support fails, i.e. Rule~\ref{itmDelete2} is `triggered', at most two forced requirements generate the failure. Since $x$ and $y$ each have individual
support in $E$, one requirement must originate from each. Suppose they arise from
\begin{equation}
	\left(x_\mu=p\ \text{or}\ z_\alpha=a\right)
	\quad\mathrm{and}\quad
	\left(y_\nu=q\ \text{or}\ z_\beta=b\right),
\end{equation}
where no $z\in D_E$ satisfies both coordinate equalities. The requirements may either prescribe different values to the same coordinate ($\alpha=\beta$), or prescribe values to different coordinates ($\alpha\neq\beta$) whose combination is absent from $D_E$. Excluding the simultaneous activation of both conditions is equivalent to the new condition,
\begin{equation}
	x_\mu=p\quad\text{or}\quad y_\nu=q.
\end{equation}
Conversely, violating such a condition precludes common support. Thus each deletion batch by Rule~\ref{itmDelete2} is represented by adding conditions similar to the existing rank-1 form. The condition description of compatibility tables therefore persists through deletion. 

If during deletion some local state list or compatibility table becomes empty, the decision problem is rejected. Alternatively, if at the fixed point all state lists and compatibility tables are non-empty then a greedy search over the states leads to a valid two multiqubit gate synthesis, that is, without requiring an extensive search over local states or backtracking. This is exactly the contents of the theorem,

\begin{theorem}[Two multiqubit gate decision and synthesis]\label{thExists2}	
	Let a symplectic $U\in GL(2n,\mathbb{F}_2)$ pass the preliminary check, $\mathrm{rank }U_{ij}=2\Leftrightarrow\mathrm{rank }U_{ji}=2$. Then $U$ has the form of Eq.~\eqref{eqU2} if and only if all local state lists and compatibility tables remain nonempty after applying the deletion rules to a fixed point.
	
	In this case, order the $L$ connected components of $G$ arbitrarily as $C_1,\ldots,C_L$. For each $\ell=1,\ldots,L$, choose any state $x_\ell\in D_\ell$	compatible, in the reduced tables, with all previous choices. Such a state always exists (with the shorthand $D_\ell=D_{C_\ell}$). The resulting axes determine $L_{\mathrm{in}}$ and $L_{\mathrm{out}}$, and Theorem~\ref{thExist2Boundaryless} constructs the central two-layer synthesis.
\end{theorem}

\begin{proof}
	Suppose a valid synthesis is given. Its axis vectors on removable qubits may be chosen to agree with the axes of 	Eq.~\eqref{eqRemovableAxes}. On every remaining component $C$, the axes specify a state $x_C\in D_C$ satisfying
	all internal constraints. Every pair $(x_C,x_{C'})$ also satisfies the cross-component constraints. Neither deletion rule removes this assignment: $x_{C^\prime}$ supports $x_C$ in component $C^\prime$, and $x_E$ supplies common support for $(x_C,x_{C^\prime})$ in every third component $E$. Thus every valid synthesis survives deletion.
	
	For the converse, suppose the fixed point has no empty domain or table, and let $x_1,\ldots,x_{\ell-1}$ be pairwise-compatible choices from its reduced tables. Fixing these states turns their conditions with component $C_\ell$ into coordinate requirements on $z\in D_\ell$. If no such $z$ existed, at most two requirements would already be unsatisfiable. If they originated from one previous component, its selected state would lack support in $C_\ell$, contradicting Rule~\ref{itmDelete1}. If they originated from two previous components, their selected pair would lack common support in $C_\ell$, contradicting Rule~\ref{itmDelete2}. Hence a compatible $x_\ell$ always exists. For $\ell=1$, any state of the nonempty domain $D_1$ may be chosen.
	
	The completed assignment satisfies all internal and cross-component axis constraints. Together with the fixed 	removable-qubit axes, it therefore yields the desired synthesis by Theorem~\ref{thExist2Boundaryless}.	
	
	We remark that if all qubits are removable, no graph components remain and the fixed removable-qubit axes already determine a valid synthesis.
\end{proof}

Applying the deletion rules is efficient, indeed for $L\leq n$ connected components and a maximum domain size $\left|D_C\right|=d\leq9$ the lists and tables contain at most $Ld+\binom{L}{2}d^2=O(L^2d^2)$ entries. A complete scan of the deletion rules costs $O(L^3d^3)$, and every scan deletes at least one entry (until reaching the fixed point). Thus repeated full scans give an $O(n^5)$ implementation.

The greedy construction tests at most $d$ candidates against at most $\ell-1$ previous choices at step $\ell$. With table lookups the total cost is $O(dL^2)=O(n^2)$. Local state enumeration and initial table construction are polynomial, and the final boundary-less synthesis costs $O(n^3)$. Thus the complete decision and synthesis algorithm runs in polynomial time.

\section{Synthesis with three multiqubit gates}\label{secThreeMQ}

Cliffords amenable to a realization with at most three multiqubit gates have the form,
\begin{equation}
	U_3=L_{\mathrm{out}}\umqz(\zeta_2)H(h')
	\umqx(\xi)H(h)\umqz(\zeta_1)L_{\mathrm{in}},
	\label{eqU3}
\end{equation}
where $\zeta_1,\xi,\zeta_2$ are symmetric binary matrices. As in the two multiqubit gate case, the single-qubit rotations at each internal boundary can be absorbed into the adjacent multiqubit gates, leaving only the two Hadamard layers.

We first consider the boundary-less problem and show that decision and synthesis have polynomial complexity. We then describe a search over the boundary layers, for which a polynomial complexity bound remains open.

\subsection{Boundary-less decomposition}

For fixed boundary layers, define,
\begin{equation}
	\widetilde U=L_{\mathrm{out}}^{-1}UL_{\mathrm{in}}^{-1}
	=\begin{pmatrix}R&V\\G&Y\end{pmatrix}.
	\label{eqThreeBlocks}
\end{equation}
We seek a decomposition,
\begin{equation}
	\widetilde U
	=\umqz(\zeta_2)H(h')\umqx(\xi)H(h)\umqz(\zeta_1).
	\label{eqThreeCentralForm}
\end{equation}
As before, write $J=\operatorname{diag}(h)$, $D=I_n+J$, and similarly for the primed matrices.

An input $z_k$ commutes with the rightmost gate, $\umqz(\zeta_1)$, while the leftmost gate, $\umqz(\zeta_2)$ preserves the $X$ components of every Pauli string. Consequently, the upper-right block $V$ depends only on the middle factor,
\begin{equation}
	Q=H(h')\umqx(\xi)H(h)
	=\begin{pmatrix}P&V\\T&W\end{pmatrix},
\end{equation}
with,
\begin{equation}
	V=D+D'+D'\xi D,\qquad
	P=I_n+D+D'+D'\xi J.
\end{equation}

The structure of $V$ provides information about the two Hadamard layers. If qubit $i$ has a Hadamard only in the right-hand layer, then $Qz_i=x_i$ thus $V_{:,i}=e_i$. Similarly, a Hadamard only in the left-hand layer requires $V_{i,:}=e_i^T$. If both Hadamards are present, then $Qz_i=z_i$ and $\widetilde U z_i=z_i$, requiring both the $i$th row and column of $V$ to vanish and $R_{i,:}=e_i^T$, see Appendix~\ref{secThreeBlockDetails}.

These conditions do not uniquely determine the Hadamard layers of a given realization. However this choice does not exclude any realizable synthesis, stated precisely in the theorem,
\begin{theorem}[Choice of Hadamard layers]
	\label{propThreeCanonicalMasks}
	A symplectic matrix $\widetilde U$ admits Eq.~\eqref{eqThreeCentralForm} with some Hadamard layers if and only if it admits that form with the Hadamard layers chosen according to,
	\begin{equation}
		(\widehat h_i,\widehat h_i')=
		\begin{cases}
			(1,0),&i\in\{k:V_{:,k}=e_k\},\\
			(0,1),&i\in\{k:V_{k,:}=e_k^T,\ V_{:,k}\ne e_k\},\\
			(1,1),&i\in\{k:V_{k,:}=0,\ V_{:,k}=0,\ R_{k,:}=e_k^T\},\\
			(0,0),&\text{otherwise}.
		\end{cases}
		\label{eqThreeCanonicalMasks}
	\end{equation}	
	The diagonal matrices are then $\widehat J=\operatorname{diag}(\widehat h)$, $\widehat D=I_n+\widehat J$ (similarly for the primed matrices).
\end{theorem}

The proof is given in Appendix~\ref{secThreeCanonicalMasks}. Its central observation is that an alternative Hadamard choice can be replaced by the prescribed choice while compensating through changes to the other matrices.

With the Hadamard layers fixed, matching the upper blocks gives,
\begin{equation}
	\begin{aligned}
		\widehat D'\xi\widehat D+V&=\widehat D+\widehat D',\\
		\widehat D'\xi\widehat J+V\zeta_1&=R+I_n+\widehat D+\widehat D',
	\end{aligned}
	\label{eqThreeLinearReconstruction}
\end{equation}
These equations are linear in the unknown entries of the $\xi$ and $\zeta_1$. Thus they can be solved with standard methods, where symmetry is enforced by parameterizing $\xi$ and $\zeta_1$ by their upper-triangular entries.

Once these equations are satisfied, a valid solution for $\umqz(\zeta_2)$ exists and is obtained directly. Indeed, we set $F=Q\umqz(\zeta_1)$ and note that the matrices $F$ and $\widetilde U$ have the same upper block row. Thus $\widetilde U F^{-1}$ has an upper block row $(I_n\ \ 0)$ and therefore, similarly to the proof in Appendix~\ref{subsecPreserving}, symplecticity ensures $\widetilde U F^{-1}$ has a single multiqubit gate realization (with a symmetric coupling matrix).

\begin{theorem}[Three multiqubit gate boundary-less decision and synthesis]
	\label{thThreeFixedBoundaries}
	A symplectic matrix $\widetilde U$ admits Eq.~\eqref{eqThreeCentralForm} if and only if Eq.~\eqref{eqThreeLinearReconstruction}, with the Hadamard layers chosen according to Eq.~\eqref{eqThreeCanonicalMasks}, has a symmetric solution $\xi,\zeta_1$.
	
	For any such solution, the remaining symmetric matrix $\zeta_2$ is uniquely determined by,
	\begin{equation}
		\umqz(\zeta_2)=
		\widetilde U\umqz(\zeta_1)
		H(\widehat h)\umqx(\xi)H(\widehat h').
		\label{eqThreeRecoverC}
	\end{equation}
	Decision and synthesis can be performed in $O(n^6)$ binary operations.
\end{theorem}

The proof is given in Appendix~\ref{subsecThreeBoundaryless}. There are $n(n+1)$ independent entries in $\xi,\zeta_1$ and at most $2n^2$ scalar equations. Gaussian elimination therefore gives the stated complexity, while recovering $\zeta_2$ costs $O(n^3)$ operations.

Different solutions of the linear system may give different realizations of the same Clifford. As in the two-gate construction, this freedom can be used to optimize additional hardware objectives.

\subsection{Recovering the boundary Cliffords}

It remains to determine the boundary layers. Each boundary layer is specified, up to phase rotations absorbed into the adjacent multiqubit gates, by a choice of Pauli axis on each qubit. There are therefore nine pairs of boundary axes per qubit. The parameterization
and absorption of the complementary-axis choices are derived in Appendix~\ref{secThreeBoundaryAxes}. Enumerating these choices and applying Theorem~\ref{thThreeFixedBoundaries} gives a complete decision and synthesis procedure with complexity $O(9^n n^6)$.

Alternatively, one can search jointly over the boundary axes and the two Hadamard layers. There are initially $9\cdot2\cdot2=36$ local choices per qubit. The block equations impose local and pairwise compatibility conditions on these choices, as derived in Appendix~\ref{secThreeLocalConstraints}. In particular, a qubit assigned a Hadamard in both layers must be removable. Testing this condition and the diagonal equations reduces each local state list to at most 24 choices, as shown in Appendix~\ref{secThreeLocalDetection}.

As in the two-gate construction, compatibility tables allow choices without support in another list to be deleted. Here, however, we do not claim that the surviving choices admit a greedy construction. The joint algorithm therefore uses backtracking and applies the a feasibility test to every complete choice. Both search procedures are described in Appendix~\ref{secThreeSearches}. Whether the boundaries can be recovered in polynomial time remains open.

\section{Additional results}

To complete the picture we show that the four multiqubit construction of Ref.~\cite{nemirovsky2026optimal} admits a deterministic polynomial-time implementation. The only nontrivial algebraic step in the synthesis is the factorization $C=E_1^{-1}E_2$ into symmetric invertible matrices~\cite{taussky1959similarity} (the paragraph before Eq. (10) of Ref.~\cite{nemirovsky2026optimal}). Such a factorization can be constructed using the Frobenius normal form together with its similarity transformation, which are realized in deterministic polynomial time~\cite{storjohann2001deterministic}. Combining this computation with the explicit symmetric factorization of companion matrices yields the required factors in polynomial time. Hence the complete four-gate synthesis is polynomial in $n$.

Furthermore, Ref.~\cite{nemirovsky2026optimal} used a four multiqubit gate synthesis of CNOT circuits, as a subroutine, with no optimality claims made for CNOT circuits. Here we show that the CNOT synthesis is in fact optimal as well with the theorem,
\begin{theorem}[Worst-case optimality for CNOT circuits]
	For every $n\ge3$, the worst-case multiqubit gate count for $n$-qubit CNOT circuits is four.
\end{theorem}

\begin{proof}
	The construction of Ref.~\cite{nemirovsky2026optimal} establishes the upper bound. Indeed, consider a qubit permutation $\Pi$ containing a cycle of length three, for example $\mathrm{SWAP}_{1,2}\mathrm{SWAP}_{2,3}$, acting trivially on all other qubits. Suppose (for the sake of contradiction) that $\Pi$ admitted a synthesis with at most three multiqubit gates in which, without loss of generality, the first multiqubit gate is $\umqz$. Removing its leftmost local layer $L$ and multiqubit gate $\umqz(\zeta)$ would leave,
	\begin{equation}
		V=\umqz(\zeta)L^{-1}\Pi,
	\end{equation}
	with a two-gate synthesis. Here we used the fact that $(\umqz(\zeta))^{-1}=\umqz(\zeta)$.
	
	With $\pi$ the permutation represented by $\Pi$, in qubit ordering we have,
	\begin{equation}
		V_{ij}=\left[\umqz(\zeta)\right]_{i,\pi(j)}L_{\pi(j)}^{-1},
	\end{equation}
	with $L_{\pi(j)}^{-1}$ the local rotation of the $\pi(j)$ qubit. The blocks of $\umqz(\zeta)$ take the form,
	\begin{equation}
		\umqz(\zeta)_{i,\pi(j)}=\begin{bmatrix} \delta_{i,\pi(j)} & 0 \\ \zeta_{i,\pi(j)} & \delta_{i,\pi(j)} \end{bmatrix},
	\end{equation}
	that is, the diagonal blocks are invertible and the off-diagonal blocks have rank at most one. Since every $L_k$ is invertible,
	\begin{equation}
		\operatorname{rank}V_{ij}=2 \quad\Longleftrightarrow\quad i=\pi(j).\label{eqRankReciprocity}
	\end{equation}
	Since $V$ admits a two-gate synthesis, its rank-two blocks must satisfy Eq.~\eqref{eqDetIffDet}, i.e. $\operatorname{rank}V_{ij}=2\Leftrightarrow\operatorname{rank}V_{ji}=2$. Combining this condition with 	Eq.~\eqref{eqRankReciprocity} gives,
	\begin{equation}
		i=\pi(j)\quad\Longleftrightarrow\quad j=\pi(i)
		\qquad(i\ne j).
	\end{equation}
	Thus every nontrivial cycle of $\pi$ must have length two, contradicting the chosen three-cycle. Since every SWAP is a product of three CNOT gates, the chosen permutation is a CNOT circuit, establishing the required lower bound.
\end{proof}

A corollary of this proof is a complete characterization of permutations. That is, a cycle-2 permutation, i.e. $i=\pi(j)$ and $j=\pi(i)$, are precisely those can be realized with three multiqubit gates. All other non-trivial permutations require four multiqubit gates. 

Lastly we remark that the zero multiqubit gate Clifford case is trivial. Indeed a purely local Clifford is straightforwardly detected in the qubit ordering, by verifying that all of its off-diagonal blocks $U_{ij}$ vanish. In which case the local layers are simply the diagonal blocks.

\section{Summary}
We have investigated Clifford synthesis using single-qubit Clifford gates and programmable multiqubit interactions, extending the previously established worst-case gate count of four to the recognition and synthesis of operations requiring fewer gates.

For a single multiqubit gate we show that a synthesis exists if and only if all qubits are removable. This criterion gives an $O(n^2)$ decision and synthesis algorithm. For two multiqubit gates, the rank-two blocks of the symplectic matrix determine a graph that couples the boundary axes. Its connected components reduce the search to local state lists of size at most nine. Compatibility conditions between components can then be resolved by deletion rules followed by a greedy construction, yielding a polynomial-time decision and synthesis algorithm.

For three multiqubit gates, we have shown that fixing the boundary layers reduces decision and synthesis to a polynomial-time calculation. The two internal Hadamard layers can be selected without exhaustive search, after which the remaining coupling matrices follow from linear equations. We give two complete procedures for recovering the boundary layers, although their worst-case runtime bounds are exponential. We also show that the four-gate construction admits a polynomial-time implementation and that four multiqubit gates are necessary in the worst case even for CNOT circuits.

These results provide a basis for compiling Clifford subroutines directly into programmable global interactions. Applications include the Clifford operations used in logical qubit encoding, and quantum error correction. For such applications, gate-count optimization can be combined with the remaining freedom in the synthesis to optimize interaction strengths, gate durations, or sensitivity to hardware errors. Determining the complexity of the general three-gate problem is a natural direction for further work.
\bibliography{references}

\appendix

\section{Additional derivation details for synthesis with one multiqubit gate}\label{secAppCalcOne}

\subsection{Single multiqubit synthesis of a Clifford preserving each $z_k$}\label{subsecPreserving}

Suppose a symplectic matrix $T$ satisfies,
\begin{equation}
	Tz_k=z_k,\qquad k=1,\ldots,n.
\end{equation}
Its last $n$ columns are therefore fixed, so,
\begin{equation}
	T=
	\begin{pmatrix}
		P&0\\
		B&I_n
	\end{pmatrix}.
\end{equation}
With,
\begin{equation}
	\Omega=
	\begin{pmatrix}
		0&I_n\\
		I_n&0
	\end{pmatrix},
\end{equation}
the symplectic condition gives,
\begin{equation}
T^T\Omega T=
	\begin{pmatrix}
		P^TB+B^TP&P^T\\
		P&0
	\end{pmatrix}
	=
	\begin{pmatrix}
		0&I_n\\
		I_n&0
	\end{pmatrix}.
\end{equation}
Consequently, $P=I_n$ and $B=B^T$. Thus, 
\begin{equation}
	T=
	\begin{pmatrix}
		I_n&0\\
		B&I_n
	\end{pmatrix}
	=\umqz(B),
\end{equation}
which proves the claim.

\subsection{Proof of single multiqubit synthesis and decision}\label{subsecSingleProof}

We prove Theorem~\ref{thExists1}, suppose first that,
\begin{equation}
	U=L_{\mathrm{out}}\umqz(\zeta)L_{\mathrm{in}},
\end{equation}
where both boundary layers are local Cliffords. For each qubit, define,
\begin{equation}
	p_k=L_{\mathrm{in}}^{-1}z_k,
	\qquad
	p'_k=L_{\mathrm{out}}z_k.
\end{equation}
Both vectors belong to $\mathcal P_k$. Since $\umqz(\zeta)$ does not modify $z_k$, we obtain,
\begin{equation}
	Up_k=p'_k.
\end{equation}
Hence every qubit is removable.

Conversely, suppose that every qubit is removable. Choose $p_k,p'_k\in\mathcal P_k$ such that $Up_k=p'_k$. Independently
on each qubit, choose local Cliffords $R_k,R'_k$ satisfying,
\begin{equation}
	R_kz_k=p_k,\qquad R'_kz_k=p'_k.
\end{equation}
These choices can be made using $R_k=S^{s_k}H^{h_k}$, indeed,
\begin{equation}
	(s_k,h_k)=
	\begin{cases}
		(0,0),&p_k=z_k,\\
		(0,1),&p_k=x_k,\\
		(1,1),&p_k=y_k.
	\end{cases}
\end{equation}
The same construction applies to $R'_k$.

Let,
\begin{equation}
	R=\prod_k R_k,\qquad R'=\prod_k R'_k,
	\qquad T=(R')^{-1}UR.
\end{equation}
For every $k$,
\begin{equation}
	Tz_k=(R')^{-1}Up_k=(R')^{-1}p'_k=z_k.
\end{equation}
The preceding subsection therefore implies $T=\umqz(\zeta)$ for a symmetric matrix $\zeta$, which is read from the lower-left block of $T$. Hence,
\begin{equation}
	U=R'\umqz(\zeta)R^{-1},
\end{equation}
proving both directions.

\section{Additional derivation details for synthesis with two multiqubit gates}\label{secAppCalcTwo}

\subsection{Reduction of the middle local layer}\label{subsecMiddleReduction}

We first justify the middle-layer form in Eq.~\eqref{eqU2}. For one qubit, define,
\begin{equation}
	Z_1(a)=
	\begin{pmatrix}
		1&0\\
		a&1
	\end{pmatrix},
	\qquad
	X_1(b)=
	\begin{pmatrix}
		1&b\\
		0&1
	\end{pmatrix},
	\qquad
	H_1=
	\begin{pmatrix}
		0&1\\
		1&0
	\end{pmatrix}.
\end{equation}
Every invertible binary $2\times2$ matrix has one of the forms
\begin{equation}
	\begin{pmatrix}
		1&b\\
		a&1+ab
	\end{pmatrix}
	=Z_1(a)X_1(b)
\end{equation}
or,
\begin{equation}
	\begin{pmatrix}
		0&1\\
		1&a
	\end{pmatrix}
	=Z_1(a)H_1.
\end{equation}
Consequently, every local Clifford layer can be written, at the symplectic level, as
\begin{equation}
	L_{\text{mid}}=S_Z(a)H(h)S_X(b),
\end{equation}
where
\begin{equation}
	S_Z(a)=
	\begin{pmatrix}
		I_n&0\\
		\operatorname{diag}(a)&I_n
	\end{pmatrix},
	\qquad
	S_X(b)=
	\begin{pmatrix}
		I_n&\operatorname{diag}(b)\\
		0&I_n
	\end{pmatrix}.
\end{equation}

After local changes of basis put the two multiqubit gates in the $Z$ and $X$ bases, respectively, the middle layer can therefore be reduced using
\begin{equation}
\umqz(\zeta)S_Z(a)
=\umqz\bigl(\zeta+\operatorname{diag}(a)\bigr)
\end{equation}
and,
\begin{equation}
S_X(b)\umqx(\xi)
=\umqx\bigl(\xi+\operatorname{diag}(b)\bigr).
\end{equation}
Only $H(h)$ remains between the multiqubit gates, yielding Eq.~\eqref{eqU2}.

\subsection{Proof of boundary-free decision and synthesis}\label{subsecBoundaryFree}

We prove Theorem~\ref{thExist2Boundaryless}. Write
\begin{equation}
	U=
	\begin{pmatrix}
		D&A\\
		B&M
	\end{pmatrix},
	\qquad
	J=I_n+D,
\end{equation}
where $D$ is diagonal. Direct multiplication gives,
\begin{equation}
	\umqz(\zeta)H(h)\umqx(\xi)
	=
	\begin{pmatrix}
		D&D\xi+J\\
		\zeta D+J&\zeta(D\xi+J)+J\xi+D
	\end{pmatrix}.
\end{equation}
Therefore any such decomposition satisfies,
\begin{equation}
A=D\xi+J,\qquad B=\zeta D+J.
\end{equation}
For $k$ with $D_{kk}=0$, the $k$th row and column of $D$ vanish, while $J_{kk}=1$. Hence,
\begin{equation}
A_{k,:}=e_k^T,\qquad B_{:,k}=e_k.
\end{equation}
This proves necessity.

For sufficiency, suppose these row and column conditions hold. Order the qubits with $K=\{k:D_{kk}=1\}$ first and $R=\{k:D_{kk}=0\}$ second. In this ordering,
\begin{equation}
	D=
	\begin{pmatrix}
		I_K&0\\
		0&0
	\end{pmatrix},
	\qquad
	J=
	\begin{pmatrix}
		0&0\\
		0&I_R
	\end{pmatrix},
\end{equation}
and the assumed conditions give,
\begin{equation}
A=
	\begin{pmatrix}
		A_{KK}&A_{KR}\\
		0&I_R
	\end{pmatrix},
	\qquad
	B=
	\begin{pmatrix}
		B_{KK}&0\\
		B_{RK}&I_R
	\end{pmatrix}.
\end{equation}

The symplectic equation $U^T\Omega U=\Omega$ implies,
\begin{align}
	D^TB+B^TD&=0,\\
	D^TM+B^TA&=I_n,\\
	A^TM+M^TA&=0.
\end{align}
Since $U$ is invertible, it also satisfies
$U\Omega U^T=\Omega$, giving
\begin{align}
	DA^T+AD^T&=0,\\
	DM^T+AB^T&=I_n.
\end{align}
The first equations in these two sets imply
\begin{equation}
	B_{KK}=B_{KK}^T,\qquad A_{KK}=A_{KK}^T.
\end{equation}
The remaining equations determine,
\begin{align}
	M_{KK}&=I_K+B_{KK}A_{KK},\\
	M_{KR}&=B_{KK}A_{KR}+B_{RK}^T,\\
	M_{RK}&=B_{RK}A_{KK}+A_{KR}^T.
\end{align}

Define,
\begin{equation}
	Q=M_{RR}+B_{RK}A_{KR}.
\end{equation}
The $RR$ block of $A^TM+M^TA=0$ is,
\begin{equation}
	A_{KR}^TM_{KR}+M_{RR}+M_{KR}^TA_{KR}+M_{RR}^T=0.
\end{equation}
Substituting the expression for $M_{KR}$ and using $B_{KK}=B_{KK}^T$ gives,
\begin{equation}
	Q+Q^T=0.
\end{equation}
Thus $Q$ is symmetric.

Now choose,
\begin{equation}
	\xi=
	\begin{pmatrix}
		A_{KK}&A_{KR}\\
		A_{KR}^T&0
	\end{pmatrix},
	\qquad
	\zeta=
	\begin{pmatrix}
		B_{KK}&B_{RK}^T\\
		B_{RK}&Q
	\end{pmatrix}.
\end{equation}
Both matrices are symmetric, and
\begin{equation}
	D\xi+J=A,\qquad \zeta D+J=B.
\end{equation}
Moreover,
\begin{align}
	M&=
	\begin{pmatrix}
		B_{KK}A_{KK}+I_K&
		B_{KK}A_{KR}+B_{RK}^T\\
		B_{RK}A_{KK}+A_{KR}^T&
		B_{RK}A_{KR}+Q
	\end{pmatrix}\\
	&=\zeta A+J\xi+D.
\end{align}
Hence,
\begin{equation}
	U=\umqz(\zeta)H(h)\umqx(\xi),
\end{equation}
which proves sufficiency.

The construction is not unique. The equations for $A$ and $B$ fix every block of $\xi$ and $\zeta$ except their $RR$ blocks. For any symmetric matrix $T$ of size $|R|\times|R|$, the choices
\begin{equation}
	\xi=
	\begin{pmatrix}
		A_{KK}&A_{KR}\\
		A_{KR}^T&T
	\end{pmatrix},
	\qquad
	\zeta=
	\begin{pmatrix}
		B_{KK}&B_{RK}^T\\
		B_{RK}&Q+T
	\end{pmatrix}
\end{equation}
give the same $U$. Indeed, the two appearances of $T$ cancel in the $RR$ block of $\zeta A+J\xi+D$.

\subsection{Every invertible binary single-qubit matrix is symplectic}\label{subsecInvertibleSymp}

Let,
\begin{equation}
	C=
	\begin{pmatrix}
		a&b\\
		c&d
	\end{pmatrix},
	\qquad
	\omega=
	\begin{pmatrix}
		0&1\\
		1&0
	\end{pmatrix}.
\end{equation}
A direct calculation gives,
\begin{equation}
	C^T\omega C=(ad+bc)\omega=(\det C)\omega.
\end{equation}
Over $\mathbb F_2$, an invertible matrix has determinant one. Thus every invertible binary $2\times2$ matrix is symplectic
and represents a single-qubit Clifford.

In particular, any nonzero vector $v\in\mathbb F_2^2$ can be completed to such a matrix by choosing any nonzero $\bar v\ne v$,
\begin{equation}
	C=\begin{pmatrix}v&\bar v\end{pmatrix}.
\end{equation}
Likewise, any nonzero row $u^T$ can be completed using a distinct nonzero row $\bar u^T$.

\subsection{Proof of the boundary criterion}\label{subsecBoundaryCrit}

We use qubit ordering and write $U_{ij}$ for the block from input qubit $j$ to output qubit $i$. Choose local matrices,
\begin{equation}
	L_{\mathrm{in},j}^{-1}
	=\begin{pmatrix}v_j&\bar v_j\end{pmatrix},
	\qquad
	L_{\mathrm{out},i}^{-1}
	=\begin{pmatrix}u_i^T\\\bar u_i^T\end{pmatrix}.
\end{equation}
Their transformed blocks are,
\begin{equation}
	\widetilde U_{ij}
	=
	\begin{pmatrix}
		u_i^TU_{ij}v_j&u_i^TU_{ij}\bar v_j\\
		\bar u_i^TU_{ij}v_j&\bar u_i^TU_{ij}\bar v_j
	\end{pmatrix}.
\end{equation}

Suppose first that the transformed matrix has the central form of Theorem~\ref{thExist2Boundaryless}. Its upper-left block
is diagonal, so,
\begin{equation}
	u_i^TU_{ij}v_j=0\quad(i\ne j),
	\qquad
	u_i^TU_{ii}v_i=d_i.
\end{equation}
Whenever $d_i=0$, the boundary-free conditions imply,
\begin{equation}
	\widetilde U_{ii}=
	\begin{pmatrix}
		0&1\\
		1&g_i
	\end{pmatrix}.
\end{equation}
This block is invertible, and hence $U_{ii}$ is invertible.

For $j\ne i$, the first row of $\widetilde U_{ij}$ vanishes, and the first column of $\widetilde U_{ji}$ vanishes. Since the local boundary matrices are invertible, these conditions are equivalent to,
\begin{equation}
u_i^TU_{ij}=0,\qquad U_{ji}v_i=0.
\end{equation}
This proves necessity.

Conversely, suppose nonzero axes $u_i,v_i$ satisfy the scalar conditions above and, whenever $d_i=0$,
\begin{equation}
	\operatorname{rank}U_{ii}=2,\qquad
	u_i^TU_{ij}=0,\qquad U_{ji}v_i=0
	\quad(j\ne i).
\end{equation}
Complete the axes to local Clifford matrices as in the preceding subsection. The upper-left block of $\widetilde U$ is then
$D=\operatorname{diag}(d)$.

For $d_i=0$, the transformed diagonal block is invertible and has upper-left entry zero. An invertible binary matrix
of this form necessarily has both off-diagonal entries equal to one. The null conditions also force the first row of
$\widetilde U_{ij}$ and the first column of $\widetilde U_{ji}$ to vanish for every $j\ne i$. Consequently,
\begin{equation}
	\widetilde A_{i,:}=e_i^T,\qquad
	\widetilde B_{:,i}=e_i.
\end{equation}
All conditions of Theorem~\ref{thExist2Boundaryless} hold. It supplies the central synthesis, and restoring the boundary
layers gives Eq.~\eqref{eqU2}.

\subsection{Axis choices for removable qubits}\label{subsecAxisChoice}

Let qubit $k$ be removable. In its two-dimensional local space, write its input and output axes as $v_k,w_k\ne0$.
The statement that the input Pauli is mapped to an output Pauli supported only on the same qubit is,
\begin{equation}
	U_{jk}v_k=0\quad(j\ne k),
	\qquad
	U_{kk}v_k=w_k.
\end{equation}
Choose,
\begin{equation}
	u_k=\omega w_k.
\end{equation}
Then,
\begin{equation}
	u_k^TU_{kk}v_k=w_k^T\omega w_k=0.
\end{equation}

We next establish the left-null conditions. A Pauli supported on a different qubit $j$ commutes with the input axis on $k$.
Clifford conjugation preserves this commutation relation. Since the image of the latter axis is supported only on $k$, for every $q\in\mathbb F_2^2$ we obtain,
\begin{equation}
	0=w_k^T\omega U_{kj}q=u_k^TU_{kj}q.
\end{equation}
Therefore,
\begin{equation}
	u_k^TU_{kj}=0\qquad(j\ne k).
\end{equation}

To show that $U_{kk}$ is invertible, choose $\bar v_k$ with,
\begin{equation}
	v_k^T\omega\bar v_k=1.
\end{equation}
Preservation of anticommutation gives,
\begin{equation}
	w_k^T\omega U_{kk}\bar v_k=1.
\end{equation}
Thus $U_{kk}\bar v_k$ is linearly independent of $w_k=U_{kk}v_k$, and,
\begin{equation}
	\operatorname{rank}U_{kk}=2.
\end{equation}
The chosen axes therefore satisfy all conditions of the boundary criterion with $d_k=0$.

Moreover, the null conditions imply
\begin{equation}
	u_k^TU_{kj}v_j=0,\qquad
	u_j^TU_{jk}v_k=0
	\quad(j\ne k)
\end{equation}
for arbitrary axes $u_j,v_j$ on the other qubits. Consequently, replacing the axes of a removable qubit by
these choices cannot violate any off-diagonal scalar condition. Conditions involving only other qubits remain unchanged.
The replacement can therefore be performed simultaneously on all removable qubits without losing a valid synthesis.

Conversely, if an axis assignment satisfies the boundary criterion with $d_k=0$, then $U_{jk}v_k=0$ for $j\ne k$, while invertibility of $U_{kk}$ ensures $U_{kk}v_k\ne0$. Hence the Pauli axis $v_k$ is mapped to a nonzero Pauli axis supported only on qubit $k$, so qubit $k$ is removable.

We may therefore choose $d_k=0$ on every removable qubit, and every non-removable qubit has $d_k=1$.

\section{Additional derivation details for synthesis with three multiqubit gates}
\label{secAppCalcThree}

\subsection{Three multiqubit gate form}
\label{secThreeBlockDetails}

Applying the reduction of the middle local layer from the two multiqubit gate construction at both internal boundaries gives Eq.~\eqref{eqU3}. The diagonal entries of $\zeta_1,\xi,\zeta_2$ include the absorbed single-qubit rotations. We use basis ordering unless stated otherwise.

Write,
\begin{equation}
	\widetilde U=
	\begin{pmatrix}R&V\\G&Y\end{pmatrix},
	\qquad
	Q=H(h')\umqx(\xi)H(h)
	=\begin{pmatrix}P&V\\T&W\end{pmatrix},
\end{equation}
where the shared block $V$ is required for a compatible middle factor. With $J=\operatorname{diag}(h)$, $D=I_n+J$, and similarly for the primed matrices, direct multiplication gives,
\begin{align}
	P&=I_n+D+D'+D'\xi J,
	\label{eqThreeP}\\
	V&=D+D'+D'\xi D,
	\label{eqThreeV}\\
	T&=D+D'+J'\xi J,
	\label{eqThreeT}\\
	W&=I_n+D+D'+J'\xi D.
	\label{eqThreeW}
\end{align}
In particular,
\begin{equation}
	P+V=I_n+D'\xi.
	\label{eqThreePplusV}
\end{equation}
The product $\widetilde U=\umqz(\zeta_2)Q\umqz(\zeta_1)$ then requires,
\begin{align}
	R&=P+V\zeta_1,
	\label{eqThreeR}\\
	G&=\zeta_2R+T+W\zeta_1,
	\label{eqThreeG}\\
	Y&=\zeta_2V+W.
	\label{eqThreeY}
\end{align}

Define the Hadamard sectors,
\begin{equation}
	\begin{aligned}
		\mathcal R&=\{i:h_i=1\},\qquad
		\mathcal R'=\{i:h_i'=1\},\\
		\mathcal K&=\{i:h_i=h_i'=0\}.
	\end{aligned}
\end{equation}
The principal submatrix $V_{\mathcal K,\mathcal K}=\xi_{\mathcal K,\mathcal K}$ is symmetric, although $V$ need not be symmetric. Equation~\eqref{eqThreeV} also gives,
\begin{align}
	i\in\mathcal R\setminus\mathcal R'
	&\ \Longrightarrow\ V_{:,i}=e_i,\\
	i\in\mathcal R'\setminus\mathcal R
	&\ \Longrightarrow\ V_{i,:}=e_i^T,\\
	i\in\mathcal R\cap\mathcal R'
	&\ \Longrightarrow\
	V_{i,:}=0,\quad V_{:,i}=0.
	\label{eqThreeSectorConditions}
\end{align}
In the last case, Eq.~\eqref{eqThreeP} additionally gives $P_{i,:}=e_i^T$, and hence $R_{i,:}=e_i^T$ by Eq.~\eqref{eqThreeR}.

\subsection{Choosing the two Hadamard layers}
\label{secThreeCanonicalMasks}

We prove that any valid factorization can be transformed into one with the prescribed Hadamard layers. We define the sets,
\begin{align}
	\mathcal E
	&=\{i:V_{:,i}=e_i\},\\
	\mathcal F
	&=\{i:V_{i,:}=e_i^T,\ V_{:,i}\ne e_i\},\\
	\mathcal Z
	&=\{i:V_{i,:}=0,\ V_{:,i}=0,\
	R_{i,:}=e_i^T\}.
\end{align}
These sets are disjoint and depend only on the upper blocks $R$ and $V$ of Eq.~\eqref{eqThreeBlocks}. The prescribed choices are $(d_i,d_i')=(0,1)$ on $\mathcal E$, $(1,0)$ on $\mathcal F$, $(0,0)$ on $\mathcal Z$, and $(1,1)$ otherwise. The equations that must be preserved by a different choice of $d_i$ and $d_i'$ are,
\begin{equation}
	\begin{aligned}
		V&=D+D'+D'\xi D,\\
		R&=P+V\zeta_1,\\
		P&=I_n+D+D'+D'\xi J,
	\end{aligned}
	\label{eqThreePreservedEquations}
\end{equation}
together with symmetry of $\xi$ and $\zeta_1$. 

Preserving these upper-block equations is sufficient to preserve the full input after adjusting $\zeta_2$. Indeed, define,
\begin{equation}
	F=H(h')\umqx(\xi)H(h)\umqz(\zeta_1).
\end{equation}
If $F$ and $\widetilde U$ have the same upper block row, then,
\begin{equation}
	\widetilde U F^{-1}
	=\begin{pmatrix}I_n&0\\C&E\end{pmatrix}.
\end{equation}
Symplecticity forces $E=I_n$ and $C=C^T$. Thus the residual is a single multiqubit gate $\umqz(\zeta_2)$, uniquely determined by the other factors.

\begin{proof}[Proof of Theorem~\ref{propThreeCanonicalMasks}]
	Suppose a valid factorization is given. We show how to replace every Hadamard choice that differs from the prescribed one while preserving Eq.~\eqref{eqThreePreservedEquations}.
	
	First, the block equations imply,
	\begin{align}
		(d_i,d_i')=(0,1)
		&\ \Longrightarrow\ V_{:,i}=e_i,\\
		(d_i,d_i')=(1,0)
		&\ \Longrightarrow\ V_{i,:}=e_i^T,\\
		(d_i,d_i')=(0,0)
		&\ \Longrightarrow\
		\begin{cases}
			V_{:,i}=0,\\
			V_{i,:}=0,\\
			R_{i,:}=e_i^T.
		\end{cases}
	\end{align}
	Consequently, an index in $\mathcal E$ can have type $(0,1)$, $(1,0)$, or $(1,1)$; an index in $\mathcal F$ can have type $(1,0)$ or $(1,1)$; and an index in $\mathcal Z$ can have type $(0,0)$ or $(1,1)$. Every index outside these sets must already have type $(1,1)$.
	
	It therefore suffices to treat the following four departures from the prescribed choices. All quantities used to define each update refer to the factorization immediately before that update.
	
	\emph{An index $i\in\mathcal E$ of type $(1,1)$.} The prescribed type is $(0,1)$. Since $V_{:,i}=e_i$ and $d_i=d_i'=1$, the first equation in Eq.~\eqref{eqThreePreservedEquations} gives,
	\begin{equation}
		D'\xi e_i=e_i.
	\end{equation}
	Set $d_i$ to zero, leaving $\xi,\zeta_1$ and $D'$ unchanged. The change in $V$ is,
	\begin{equation}
		\Delta V=e_ie_i^T+D'\xi e_ie_i^T=0.
	\end{equation}
	Moreover,
	\begin{equation}
		P+V=I_n+D'\xi
	\end{equation}
	is unchanged, so $P$ is unchanged as well. Thus $R=P+V\zeta_1$ is preserved, and the new type is the prescribed $(0,1)$.
	
	\emph{An index $i\in\mathcal F$ of type $(1,1)$.} The prescribed type is $(1,0)$. Set $r=P_{i,:}$ and change $d_i'$ to zero. Because $V_{i,:}=e_i^T$, this changes the $i$th row of $V$ by $e_i^T+V_{i,:}=0$ and leaves all other rows unchanged. Hence $V$ is preserved. The corresponding change in $P$ is,
	\begin{equation}
		\Delta P=e_ir.
	\end{equation}
	
	To compensate this change, note that $d_i=1$ gives $J_i=0$, and the original type $(1,1)$ therefore satisfies $Pe_i=e_i$. Using $PV^T=VP^T$ and $V^Te_i=e_i$ gives,
	\begin{equation}
		Vr^T=VP^Te_i=PV^Te_i=Pe_i=e_i.
	\end{equation}
	Make the symmetric update,
	\begin{equation}
		\zeta_1\mapsto\zeta_1+r^Tr.
	\end{equation}
	Its contribution to $V\zeta_1$ is,
	\begin{equation}
		V(r^Tr)=e_ir=\Delta P.
	\end{equation}
	The two changes cancel over $\mathbb F_2$, so $R=P+V\zeta_1$ is preserved. The new type is the prescribed $(1,0)$.
	
	\emph{An index $i\in\mathcal E$ of type $(1,0)$.} The prescribed type is $(0,1)$. Here both $V_{:,i}=e_i$ and $V_{i,:}=e_i^T$. We first change the type to $(1,1)$ and then apply the first case.
	
	Before changing the Hadamard choices, replace the $i$th row and column of $\xi$ by, 
	\begin{equation}
		\xi_{ii}=1,\qquad
		\xi_{ij}=\xi_{ji}=0\quad(j\ne i).
	\end{equation}
	This preserves symmetry and leaves $P,V$ unchanged. To see this, $d_i'=0$ suppresses the $i$th row of $\xi$ in both $D'\xi D$ and $D'\xi J$. For the $i$th column, the original condition $V_{:,i}=e_i$ gives $D'\xi e_i=0$, while $J_i=0$ suppresses that column in $D'\xi J$.
	
	Now change $d_i'$ to one. With the modified $\xi$, the change in $V$ is zero, whereas,
	\begin{equation}
		\Delta P=e_ie_i^T.
	\end{equation}
	Since $Ve_i=e_i$, the symmetric update,
	\begin{equation}
		\zeta_1\mapsto\zeta_1+e_ie_i^T
	\end{equation}
	compensates $\Delta P$ and preserves $R$. The type is now $(1,1)$, which the first case changes to the prescribed $(0,1)$.
	
	\emph{An index $i\in\mathcal Z$ of type $(1,1)$.} The prescribed type is $(0,0)$. Since $V_{i,:}=0$ and $R_{i,:}=e_i^T$, the equation $R=P+V\zeta_1$ implies,
	\begin{equation}
		P_{i,:}=e_i^T.
	\end{equation}
	Using $P+V=I_n+D'\xi$ and $d_i'=1$ then gives $\xi_{i,:}=0$. Symmetry also gives $\xi_{:,i}=0$. Setting both $d_i$ and $d_i'$ to zero therefore preserves $V$ and $P$: the diagonal changes in $D+D'$ cancel, and all affected interaction terms vanish. Thus $R$ is preserved and the new type is the prescribed $(0,0)$.
	
	These transformations exhaust all choices that differ from the prescription. Each transformation changes the Hadamard choices only at its selected index and preserves $R,V$. The sets $\mathcal E,\mathcal F,\mathcal Z$ therefore remain unchanged throughout. Applying the transformations successively gives the prescribed Hadamard layers. The residual argument above supplies the corresponding symmetric $\zeta_2$, so the resulting factorization represents the same $\widetilde U$.
	
	The converse is immediate, since a factorization with the prescribed Hadamard layers is a particular three-gate factorization.
\end{proof}

\subsection{Proof of boundary-less decision and synthesis}\label{subsecThreeBoundaryless}

\begin{proof}[Proof of Theorem~\ref{thThreeFixedBoundaries}]
	If a synthesis exists, Theorem~\ref{propThreeCanonicalMasks} supplies 	one with the prescribed Hadamard layers. Its symmetric matrices $\xi$ and $\zeta_1$ satisfy Eq.~\eqref{eqThreeLinearReconstruction}, proving necessity.
		
	Conversely, any symmetric solution $\xi,\zeta_1$ matches the upper blocks of $\widetilde U$. The residual argument in Appendix~\ref{secThreeCanonicalMasks} then supplies the unique symmetric $\zeta_2$ for the selected factors, giving Eq.~\eqref{eqThreeRecoverC}.
	
	Parameterizing $\xi,\zeta_1$ by their upper-triangular entries gives $n(n+1)$ unknowns and at most $2n^2$ scalar equations. Gaussian elimination costs $O(n^6)$ operations. Choosing the Hadamard layers costs $O(n^2)$, and computing the residual costs $O(n^3)$.
\end{proof}

\subsection{Parameterization of the boundary Cliffords}\label{secThreeBoundaryAxes}

Temporarily use qubit ordering, and let $U_{ij}$ be the $2\times2$ block of the original input from qubit $j$ to qubit $i$. Write
\begin{equation}
	M_i=L_{\mathrm{out},i}^{-1}=\begin{pmatrix}u_i^T\\\bar u_i^T\end{pmatrix},
	\quad
	N_i=L_{\mathrm{in},i}^{-1}=\begin{pmatrix}\bar v_i&v_i\end{pmatrix}.
	\label{eqThreeLocalAxes}
\end{equation}
Here $u_i,v_i\in\mathcal A$, with $\mathcal A$ the set of three nonzero axis vectors defined above, and the barred vectors complete the local matrices to invertible matrices. In this section $v_i$ is the second column of $L_{\mathrm{in},i}^{-1}$, rather than the first as in the two-gate construction, because the conditions concern the upper-right block of $\widetilde{U}$.

The transformed entries are
\begin{equation}
	V_{ij}=u_i^TU_{ij}v_j,\qquad R_{ij}=u_i^TU_{ij}\bar v_j.
	\label{eqThreeContractions}
\end{equation}

For each axis, choose either independent complement. The two possible choices differ by adding the axis itself. On the output side this change is absorbed into a diagonal entry of $\zeta_2$, and on the input side into a diagonal entry of $\zeta_1$. Thus only the nine pairs $(u_i,v_i)$ need be considered for each qubit. Including the two Hadamard choices gives the local state,
\begin{equation}
	q_i=(u_i,v_i,d_i,d_i'),\qquad |\mathcal A|^2\cdot2^2=36.
	\label{eqThreeJointState}
\end{equation}

\subsection{Local compatibility conditions}\label{secThreeLocalConstraints}

The diagonal of Eq.~\eqref{eqThreeV} requires
\begin{equation}
	u_i^TU_{ii}v_i=d_i+d_i'+d_i'd_i\xi_{ii}
	\quad\text{for some }\xi_{ii}\in\mathbb F_2.
	\label{eqThreeUnary}
\end{equation}
For $i\ne j$, symmetry of $\xi$ requires a shared entry $\xi_{ij}=\xi_{ji}$ such that
\begin{equation}
	V_{ij}=d_i'd_j\xi_{ij},\qquad
	V_{ji}=d_j'd_i\xi_{ij}.
	\label{eqThreeSharedBit}
\end{equation}
With $\alpha=d_i'd_j$, $\beta=d_j'd_i$, this gives the table
\begin{equation}
	\begin{array}{c|l}
		(\alpha,\beta)&\text{required condition}\\\hline
		(0,0)&V_{ij}=V_{ji}=0\\
		(1,0)&V_{ji}=0\\
		(0,1)&V_{ij}=0\\
		(1,1)&V_{ij}=V_{ji}.
	\end{array}
	\label{eqThreePairTable}
\end{equation}
The unary test and these pair tests are necessary and sufficient for a symmetric $\xi$ satisfying the upper-right equation alone: its diagonal entries and unordered pairs can be chosen independently. They do not ensure the other block equations.

Equation~\eqref{eqThreeY} gives the further necessary condition
\begin{equation}
	Vy=0\ \Longrightarrow\ Yy=Wy.\label{eqThreeKernelCondition}
\end{equation}
In particular, $d_j=d_j'=0$ implies $V_{:,j}=0$, $W_{:,j}=e_j$, and hence $\widetilde U z_j=z_j$. For $i\ne j$ this requires $U_{ij}v_j=0$. Similarly $d_i=d_i'=0$ implies $V_{i,:}=0$, $P_{i,:}=e_i^T$, and $R_{i,:}=e_i^T$, requiring $u_i^TU_{ij}=0$ for $j\ne i$. The diagonal condition is
\begin{equation}
	d_i=d_i'=0\ \Longrightarrow\
	M_iU_{ii}N_i=\begin{pmatrix}1&0\\ *&1\end{pmatrix}.
	\label{eqThreeZeroMaskDiagonal}
\end{equation}
The following construction imposes these local conditions for qubits with $d_i=d_i'=0$.

\subsection{Removable qubits and local state lists}\label{secThreeLocalDetection}

Define
\begin{align}
	\mathcal V_i&=\{v\in\mathcal A:U_{ki}v=0\text{ for every }k\ne i\},\\
	\mathcal T&=\{i:\mathcal V_i\ne\varnothing\}.
	\label{eqThreeLocalCandidates}
\end{align}
Thus $\mathcal T$ is the set of removable qubits, and $\mathcal V_i$ contains their possible input axes. For $v\in\mathcal V_i$, invertibility of $U$ ensures $U_{ii}v\ne0$, so the corresponding Pauli string remains supported only on qubit $i$. Testing three axes per qubit computes all lists in $O(n^2)$ operations and $O(n)$ additional storage. Since each list is the nonzero part of $\bigcap_{k\ne i}\ker U_{ki}$, its size belongs to $\{0,1,3\}$.

If $i\in\mathcal R\cap\mathcal R'$ in a valid realization, the middle circuit fixes $z_i$, so necessarily $i\in\mathcal T$ and $v_i\in\mathcal V_i$. Conversely, each $v_i\in\mathcal V_i$ determines a unique output row axis
\begin{equation}
	w_i=U_{ii}v_i,\qquad
	u_i=\omega w_i,\qquad \omega=\begin{pmatrix}0&1\\1&0\end{pmatrix}.
	\label{eqThreeLocalAxisRecovery}
\end{equation}
Indeed $u_i^Tw_i=0$, while every independent complement obeys $\bar u_i^Tw_i=1$. Thus $N_i(0,1)^T=v_i$ and $M_iw_i=(0,1)^T$, giving $\widetilde U z_i=z_i$. Symplecticity also implies $x_i^T\widetilde U=x_i^T$. Consequently,
\begin{equation}
	V_{:,i}=0,\quad V_{i,:}=0,\quad
	R_{i,:}=e_i^T,\quad Y_{:,i}=e_i.
	\label{eqThreeLocalIdentities}
\end{equation}
The choices can be made simultaneously for all $i\in\mathcal T$, since they specify disjoint local rotations. Hence the candidate lists characterize exactly this local boundary normalization.

For the joint search retain the type-$(0,0)$ states exactly as
\begin{equation}
	\mathcal D_i^{00}=\{(\omega U_{ii}v,v,0,0):v\in\mathcal V_i\}.
	\label{eqThreeZeroMaskDomain}
\end{equation}
An empty $\mathcal V_i$ excludes the choice $d_i=d_i'=0$. When $\mathcal V_i$ contains one axis, this choice fixes both boundary axes; when it contains three axes, three boundary-axis pairs remain. These states satisfy all the row, column, and diagonal conditions associated with $d_i=d_i'=0$.

To count the complete initial domains after this preprocessing and Eq.~\eqref{eqThreeUnary}, let
\begin{equation}
	m_i=\#\{(u,v)\in\mathcal A^2:u^TU_{ii}v=1\}.
\end{equation}
Type $(1,1)$ contributes nine states, each mixed type contributes $m_i$, and type $(0,0)$ contributes $|\mathcal V_i|$. Therefore
\begin{equation}
	|\mathcal D_i|=9+2m_i+|\mathcal V_i|.\label{eqThreeDomainCount}
\end{equation}
For every nonzero image $U_{ii}v$, exactly two axes $u$ give contraction one. This yields
\begin{equation}
	\begin{array}{c|c|c}
		\operatorname{rank}U_{ii}
		& m_i
		& |\mathcal D_i| \\\hline
		0 & 0 & 9 \\
		1 & 4 & 17 \\
		2 & 6 & 21+|\mathcal V_i|\le24.
	\end{array}
	\label{eqThreeDomainTable}
\end{equation}
Indeed, Appendix~\ref{subsecAxisChoice} shows that every removable qubit has an invertible diagonal block $U_{ii}$. Since $\mathcal V_i\ne\varnothing$ precisely when qubit $i$ is removable, we have,
\begin{equation}
	\operatorname{rank}U_{ii}<2
	\quad\Longrightarrow\quad
	\mathcal V_i=\varnothing.
\end{equation}
Consequently, Eq.~\eqref{eqThreeDomainCount} gives domain sizes $9$ and $17$ when $\operatorname{rank}U_{ii}=0$ and $1$, respectively. When $\operatorname{rank}U_{ii}=2$, the possible values $|\mathcal V_i|\in\{0,1,3\}$ give domain sizes $21$, $22$, or $24$. Thus $q=\max_i|\mathcal D_i|\le24$. Also,
\begin{equation}
	U_{ii}=0\ \Longrightarrow\ d_i=d_i'=1\label{eqThreeForcedMasks}
\end{equation}
in every valid realization: mixed types require a diagonal contraction of one, and type $(0,0)$ requires a nonzero local output.

A qubit belonging to both Hadamard layers must therefore be removable. Unlike the two-gate construction, we have not shown that every removable qubit can be assigned to this sector without excluding a valid synthesis. The search therefore retains the other Hadamard choices.

\subsection{Decision and synthesis algorithms}\label{secThreeSearches}

\paragraph{Axes-only search.}
Enumerate $p_i=(u_i,v_i)\in\mathcal A^2$ with fixed independent complements. For each complete assignment, assemble $M=L_{\mathrm{out}}^{-1}$ and $N=L_{\mathrm{in}}^{-1}$ in basis ordering, compute $\widetilde{U}=MUN$, and apply the fixed-boundary algorithm of Theorem~\ref{thThreeFixedBoundaries}. If its linear system is consistent, recover $\zeta_2$ and verify Eq.~\eqref{eqU3} by multiplication; otherwise continue. The Hadamard layers are chosen anew for each transformed input $\widetilde{U}$. At most $9^n$ assignments, each costing $O(n^6)$, give the bound $O(9^n n^6)$.

\paragraph{Joint search over axes and Hadamard layers.}
For each qubit, construct the local state list $\mathcal D_i$ and compatibility tables using Eq.~\eqref{eqThreeSharedBit} and the conditions for $d_i=d_i'=0$. Repeatedly delete any state having no compatible state in another list. If a list becomes empty, reject the current branch. Otherwise, choose a list with the smallest number of remaining states greater than one, fix one of its states, and repeat the deletion procedure. If the choice fails, return to that list and try its next state.

At a complete assignment, form $\widetilde U$ and solve Eq.~\eqref{eqThreeLinearReconstruction}, replacing $\widehat D,\widehat D',\widehat J$ by the selected matrices $D$, $D'$ and $J$. If the system is inconsistent, backtrack to the preceding choice. For any consistent solution $\zeta_1$ and $\xi$, complete the synthesis from,
\begin{equation}
	\umqz(\zeta_2)=\widetilde U\umqz(\zeta_1)H(h)\umqx(\xi)H(h').
\end{equation}
We have shown above that such a $\zeta_2$ is guaranteed to exist. Set $L_{\mathrm{out}}=M^{-1}$, $L_{\mathrm{in}}=N^{-1}$ and verify the full product. The local compatibility conditions do not replace this final feasibility test.

\paragraph{Correctness and complexity.}
Both procedures are sound because every output is reconstructed by the upper-block equations and verified. For completeness, any valid factorization supplies boundary axes, with changes of complementary axes absorbed into $\zeta_1,\zeta_2$. For axes-only search, Theorem~\ref{propThreeCanonicalMasks} guarantees a successful reconstruction for that assignment. For the joint search, its boundary axes and Hadamard choices satisfy every local compatibility condition. While the branch agrees with this assignment, each of its states has its true partners as supports, so arc consistency cannot delete it. Exhaustive branching reaches a consistent leaf.

For joint search, pair-table construction and storage cost $O(n^2q^2)$, with $q\le24$. Propagation per node is polynomial in $n,q$, and a leaf's dense reconstruction costs $O(n^6)$. There may nevertheless be up to $24^n$ complete assignments. The smaller enumeration bound for the axes-only search does not establish better practical performance. Including the Hadamard choices enlarges the local state lists but allows additional compatibility tests during the search. Conditions that depend on a particular Hadamard choice cannot be imposed before that choice is made. A practical comparison requires benchmarks.

If the search is stopped before all branches have been explored, the result is undetermined. Nonexistence is certified only after exhaustive search.

\end{document}